\documentclass[aps,prl,reprint,amsmath,amssymb,superscriptaddress,floatfix,nofootinbib]{revtex4-2}

\usepackage{graphicx}
\usepackage{bm}                 
\usepackage{braket}              
\usepackage{xcolor}
\usepackage[normalem]{ulem}

\usepackage{hyperref}
\hypersetup{colorlinks=true,linkcolor=blue,citecolor=blue,urlcolor=blue}
\usepackage{cleveref}

\begin{document}

\title{Large scale variational preparation of MPS with optimal depth scaling in correlation length}

\author{Riccardo Cioli}
\affiliation{Institute for Theoretical Physics, University of Cologne, D-50937 Köln, Germany}
\affiliation{Forschungszentrum Jülich GmbH, Institute of Quantum Control, Peter Grünberg Institut (PGI-8), 52425 Jülich, Germany}

\author{David Aram Korbany}
\affiliation{Dipartimento di Fisica e Astronomia, Università di Bologna and INFN, Sezione di Bologna, via Irnerio 46, 40126 Bologna, Italy}

\date{\today}

\begin{abstract}
   
    We propose a classical variational algorithm to approximately compile a quantum many-body state of finite correlation length $\xi$, represented as a matrix product state (MPS), into a shallow-depth quantum circuit of two-qubit gates. The algorithm truncates the prepared state at every intermediate depth, making the cost function efficiently computable but non-linear. To compute the non-trivial gradient, we implement automatic differentiation rules. We study spin chains of up to $300$ sites, and find the depths of the circuits to be consistent with the optimal $\tilde O(\xi)$ scaling. An explicit dependence on the bond dimension of the MPS representing the state is excluded.

\end{abstract}

\maketitle

\textit{Introduction}---
Preparing many-body states on a quantum computer is a fundamental and challenging task in quantum computation and quantum simulation \cite{zalka1998simulating, ward2009preparation,Cirac:2012huh,RevModPhys.86.153,cerezo2021variational}. Most quantum computers manipulate qubits via a set of elementary two-qubit operations, or gates, compiled in a so-called quantum circuit. General strategies to find a circuit that prepares a given $N$-qubit wavefunction typically require a number of gates that scales exponentially in $N$~\cite{nielsen2002quantum}, making them experimentally unfeasible even for relatively small system sizes. This is especially true in the current era of noisy intermediate-scale quantum (NISQ) devices~\cite{preskill2018quantum,arute2019quantum,bluvstein2022quantum,daley2022practical,kim2023evidence}, where the number of operations is strongly limited by decoherence effects, motivating new efforts in devising efficient protocols to reduce the cost of state preparation.

In many cases, we can devise more efficient strategies exploiting additional structure of the states to be prepared, a prototypical example being the so-called matrix product states (MPS)~\cite{cirac2020matrix}, which accurately represent ground states of 1D local Hamiltonians~\cite{cirac2020matrix}. It was realized early on that MPS can be prepared by staircase circuits of depth linear in $N$~\cite{schon2005sequential}. Recent advances have substantially improved this scaling. For example, constructive algorithms to prepare short-range correlated MPS with local circuits of depth $O(\log N)$ have emerged~\cite{malz2024preparation, murota2026exactlogdepth}, and the scaling in $N$ was proved to be optimal~\cite{malz2024preparation}. However, the circuits obtained with such algorithms are made of gates which in general act on multiple qubits, and it may be difficult in practice to break them down into two-qubit gates. Additionally, this conversion introduces a prefactor in the scaling which is polynomial in the bond dimension of the MPS to prepare, leading to a large overhead in the depth of the circuit that quickly makes it impractical. Thus, subsequent work has focused on developing alternative algorithms achieving better efficiency under typical hardware constraints, such as restricting to two-qubit gates only~\cite{jaderberg2025variationalpreparationnormalmatrix, mansuroglu2025preparationcircuitsmatrixproduct, wei2026statepreparation, szoldra2026scalablepreparation}.

\begin{figure*}
    \centering\includegraphics[width=\textwidth]{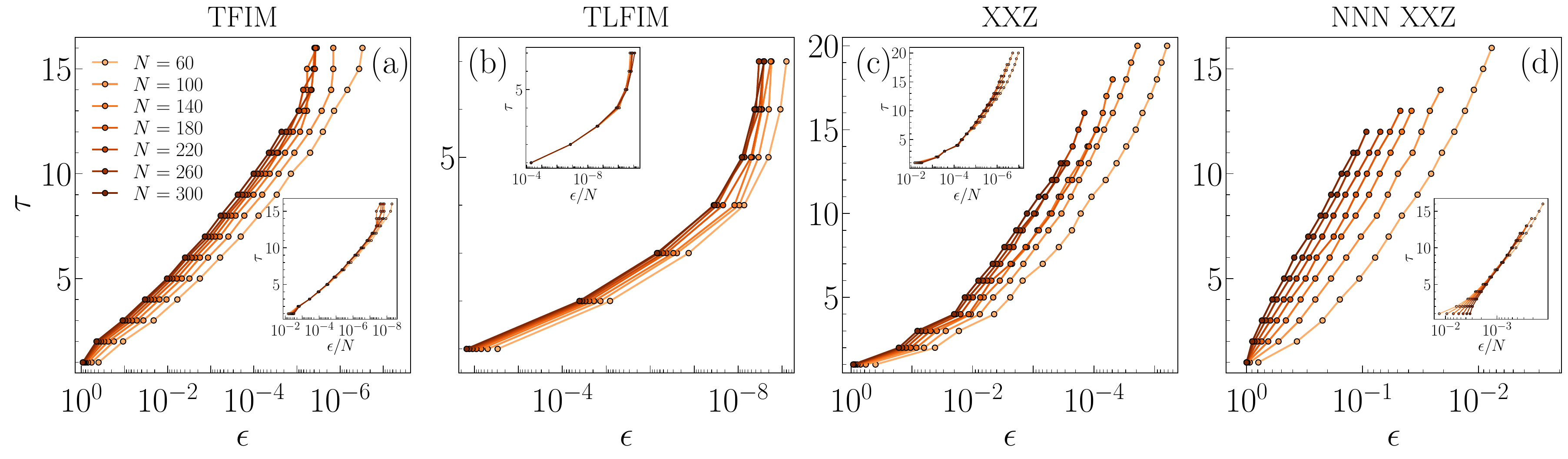}
    \caption{Depth $\tau$ of the brickwork circuit required to prepare the ground state of a local gapped Hamiltonian to global error $\epsilon$, for increasing system size $N$. (a) Ground state of the transverse field Ising model (TFIM) in the paramagnetic phase, represented by a MPS of bond dimension $\chi_{\mathrm{TFIM}}=9$. (b) TFIM with longitudinal field (TLFIM), $\chi_{\mathrm{TLFIM}}=4$. (c) XXZ model in the antiferromagnetic phase, $\chi_{\mathrm{XXZ}}=24$. (d) XXZ with next nearest-neighbour (NNN) interactions, $\chi_{\mathrm{NNN}}=66$. Insets display scaling with $\epsilon/N$.}
    \label{fig:ground_states}
\end{figure*}

A common denominator between many of these approaches is the use of classical variational optimization. In this setting, one aims to determine the circuit that prepares a given target MPS by numerically minimizing a suitable cost function, with the unitaries that compose the circuit playing the role of variational parameters~\cite{dov2024approximateencoding, rudolph2024decomposition}. To be specific, consider a target MPS $\ket{\psi_{\rm{targ}}}$ of bond dimension $\chi_{\rm{targ}}$ which is short-range correlated and a local quantum circuit $\mathcal{U}^{(\tau)}$ of depth $
\tau$, i.e.~a $N$-qubit unitary $\mathcal{U}^{(\tau)} =U^{(\tau)}U^{(\tau-1)}\ldots U^{(1)}$ with $U^{(j)}=\bigotimes_{i=1}^{N/2} u_i^{(j)}$, where $u_i^{(j)}$ is a unitary (gate) acting on qubits $(2i-1, 2i)$ if $j$ odd, $(2i, 2i+1)$ otherwise. Then, the cost function typically takes a form similar to
\begin{equation}\label{eq:trace_fid}
\epsilon(\{u_i\}) = 1-|\braket{\psi_{\rm{targ}}|\mathcal{U}^{(\tau)}(\{u_i\})|P}|,\quad \ket{P} = \ket{0}^{\otimes N}\,.
\end{equation}
In general, evaluating this cost function accurately has a computational cost that scales exponentially in $\tau$, as the bond dimension required to represent $\mathcal{U}\ket{P}$ accurately as a MPS grows as $2^\tau$. This exponential overhead is what limits in practice the scalability of these methods. Consequently, many existing attempts to prepare ground states of physical Hamiltonians variationally have been restricted to low circuit depths and small system sizes.

In this Letter, we propose a state preparation algorithm that overcomes this barrier by combining the approach with MPS truncation methods, which makes the cost function efficiently computable at the price of making its gradient computation non-trivial.  We implement custom automatic differentiation rules to compute gradients exactly and efficiently~\cite{liao2019differentiable}. This combination has significant implications. On the implementation side, it allows us to carry out optimization by updating all gates simultaneously, an approach which we find significantly outperforms sweeping-based methods. On the practical side, it enables us to reach beyond state-of-the-art state preparation fidelities and system sizes. In turn, this allows us to study scaling of the circuit depth in the relevant state parameters. For prototypical spin chains (including non-integrable models), we find data consistent with $\tau=O(\xi~\rm{polylog}(N/\xi\epsilon))$, linear in the correlation length $\xi$ and independent from the bond dimension $\chi_{\rm{targ}}$. Indeed, standard lightcone arguments indicate that the depth should scale linearly with the correlation length. In \cite{SM}, we show that for short-range correlated states there is a lower bound $\tau\ \gtrsim\ \frac{\xi}{4}\,\log\frac{N}{\xi\,\epsilon}$. Thus, the depth-scaling w.r.t.~to $\xi$ can be seen as optimal up to log factors.

\textit{MPS and Hamiltonian ground states}---We consider systems of $N$ qubits in one spatial dimension, with Hilbert space $\mathcal{H}_N=\otimes_j\mathcal{H}_j$. Here, $\mathcal{H}_j = \mathrm{span}\{|0\rangle, |1\rangle\}$ is the local space associated with each qubit, and we denote with $\ket{i_1, \ldots, i_N}\equiv \ket{i_1}\otimes\ldots\otimes\ket{i_N}$ the computational basis of $\mathcal{H}_N$.

In the following, we will be interested in short-range correlated (SRC) states, that is, states which have exponential clustering of correlation functions: for any two local observables $O_k$ and $O_l$ at distance $r \sim |k-l|\gg1$
\begin{equation}\label{eq:cluster}
	\braket{O_{k}O_{l}} -\braket{O_{k}}\braket{O_{l}} \sim e^{-r/\xi}\,,
    \end{equation}
where $\braket{O} = \braket{\psi|O|\psi}$ and the quantity $\xi<\infty$ is the correlation length. In the absence of symmetries, all $1D$ local, gapped Hamiltonians have a unique SRC ground state \cite{chen2011classification, schuch2011classifying, hastings2006spectral}.\footnote{Note that these states satisfy the area law with a finite correlation length, in contrast to other known area law states, such as the GHZ state. The GHZ state has a connected correlator $\langle Z_iZ_{i+r}\rangle = 1$ which does not decay with the distance. For such states, which correspond to superpositions of symmetry-broken ground states, one has $\xi=\infty$.}

SRC states (and more generally area law states) can be represented efficiently by MPS~\cite{hastings2007area,arad2013area,Brand_o_2013}. Recall a MPS is a quantum state defined by the wavefunction
\begin{equation}\label{eq:mps_open_boundaries}
	\ket{\psi}= \sum_{i_1,...,i_N} {\rm Tr}\left[BA_1^{i_1}A_2^{i_2}\dots A_N^{i_N}\right]\ket{i_1,i_2,\dots i_N}\,,
\end{equation}
where $(A_k^{i})_{\alpha \beta}$ is a matrix of dimension $\chi_{k-1}\times \chi_k$, while $B$ is a $\chi_{N}\times \chi_{0}$ matrix encoding the boundary conditions. The maximum value $\chi$ of the integers $\chi_k$ is known as the \emph{bond dimension}, to be distinguished from the local \emph{physical dimension} ${\rm dim}(\mathcal{H}_j)=2$. When all the tensors are equal, $A_k=A$, and $B=\openone$, the MPS are manifestly translation invariant (TI).

In practice, given a 1D gapped, local Hamiltonian, an explicit MPS approximation of its SRC ground state can be obtained numerically using the DMRG algorithm~\cite{white1992dmrg,schollwock2011density}. Moreover, SRC ground states are adiabatically connected to a product state, which means that there exist local shallow-depth circuits preparing them starting from a product state~\cite{hastings2005quasi,haah2021quantum,Coser2019classificationof}. However, no practical efficient algorithm to obtain such a circuit from the Hamiltonian is known.
A natural route for preparing SRC states is thus to first obtain a MPS representation, denoted $\ket{\psi_{\rm{targ}}}$ in the following, and then find a local circuit $\mathcal{U}^{(\tau)}$ such that, as in Eq.~\eqref{eq:trace_fid}, the distance between  $\ket{\psi^{(\tau)}} = \mathcal{U}^{(\tau)}\ket{P}$ and $\ket{\psi_{\rm{targ}}}$ is upper bounded by a specified error $\epsilon$.

\textit{Variational preparation of MPS}---A natural approach is to make use of variational algorithms. We consider a depth-$\tau$ brickwork circuit of two-qubit gates $\mathcal{U}^{(\tau)}(\{u_i\})$, where each unitary gate is represented classically as a $4 \times 4$ complex matrix, whose real and imaginary parts are treated as variational parameters subject to the unitary constraint. We call $|\psi_{\chi}^{(\tau)}(\{u_i\})\rangle$ the MPS of bond dimension $\chi$ obtained by applying $\mathcal{U}^{(\tau)}(\{u_i\})$ on the product state $\ket{P}=\ket{0}^{\otimes N}$ in the style of the time-evolving block decimation (TEBD) algorithm~\cite{schollwock2011density}. To this end, we represent $\ket{P}$ as a MPS of bond dimension 1 as in Eq.~\eqref{eq:mps_open_boundaries}, and apply each $u_i$ acting on sites $(j,j+1)$ via a contraction with the MPS tensors $A_j, A_{j+1}$, followed by a singular value decomposition (SVD) to obtain the updated tensors $\tilde{A}_j, \tilde{A}_{j+1}$. Crucially, after each SVD we retain only the first $\chi$ singular values in order of magnitude, a procedure which is known as truncation~\cite{schollwock2011density} and which is the core routine of efficient MPS algorithms. Note that discarding singular values leads to a decrease in the norm of $\ket{\psi_\chi^{(\tau)}}$, a point which will become important later.

Our objective is then to minimize the log-fidelity\footnote{Since $-\log x\ge 1-x$ for $0<x\le1$, $F$ upper bounds the error $\epsilon$ of Eq.~\eqref{eq:trace_fid}. It is also numerically stable, since it is a sum of logarithms of the norms discarded at each truncation~\cite{SM}.} with the target state
\begin{equation}
    F(\{u_i\}) = -\log(|\braket{\psi_{\rm{targ}}|\psi_\chi^{(\tau)}}|)
    \label{eq:cost}
\end{equation}
subject to constraints $u_j^{\dagger}u_j=u_ju_j^{\dagger}=\openone \ \forall \ j$. For this task, we use a standard non-linear Riemannian gradient-based optimization algorithm  \cite{hauru2021riemannian, boumal2023intromanifolds}: since the constraints define a manifold, the cost function, its gradient, and the whole optimization procedure can be defined intrinsically without ever leaving the constrained space. This avoids the need to choose a parametrization for the gates, which usually leads to some search directions being weighted differently from others, hindering the optimization. 

Because the state $\ket{\psi_\chi^{(\tau)}}$ is not normalized after each truncation, the overlap in Eq.~\ref{eq:cost} is lowered any time non-zero singular values are discarded, which happens if there is a non-negligible weight in the spectrum of singular values beyond position $\chi$. This implies that the cost function automatically favours circuits for which the intermediate state obtained after applying the first $i$ layers is already well approximated by a MPS of bond dimension $\chi_i \leq \chi$.

Heuristically, we expect that such circuits exist if the target state $\ket{\psi_{\rm{targ}}}$ is adiabatically connected to a product state. In that case, we expect that the optimizer will find a circuit such that at every intermediate depth $i$ the intermediate state is approximately the ground state of some gapped local parent Hamiltonian (namely the Hamiltonian along the adiabatic path), which has an efficient MPS representation. Since the initial state is a product state, we also expect the bond dimension $\chi_i$, quantifying the entanglement growth during the evolution, to grow monotonically towards the bond dimension of the target $\chi_{\rm{targ}}$. This suggests that by enforcing $\chi=O(\chi_{\rm{targ}})$ the optimization remains efficient at all depths, and no entanglement barrier is encountered. 

Furthermore, the quasi-adiabatic continuation~\cite{hastings2005quasi,coser2019classification} guarantees that such a circuit of depth $O(\xi~ \rm polylog(\frac{N}{\epsilon}))$ exists.
As mentioned in the introduction, we also have a lower bound $\tau\ \gtrsim\ \frac{\xi}{4}\,\log\frac{N}{\xi\,\epsilon}$ \cite{SM}. If the optimizer succeeds in finding circuits whose depth scales linearly in $\xi$, up to log factors, we expect the prefactor not to depend explicitly on $\chi_{\rm{targ}}$, as long as $\ket{\psi_{\rm{targ}}}$ accurately represents the SRC ground state. That being said, we still expect a state dependent prefactor.

Before investigating these questions numerically, we address some problems arising in the numerical implementation of this variational approach.

\begin{figure*}
    \centering\includegraphics[width=0.88\textwidth]{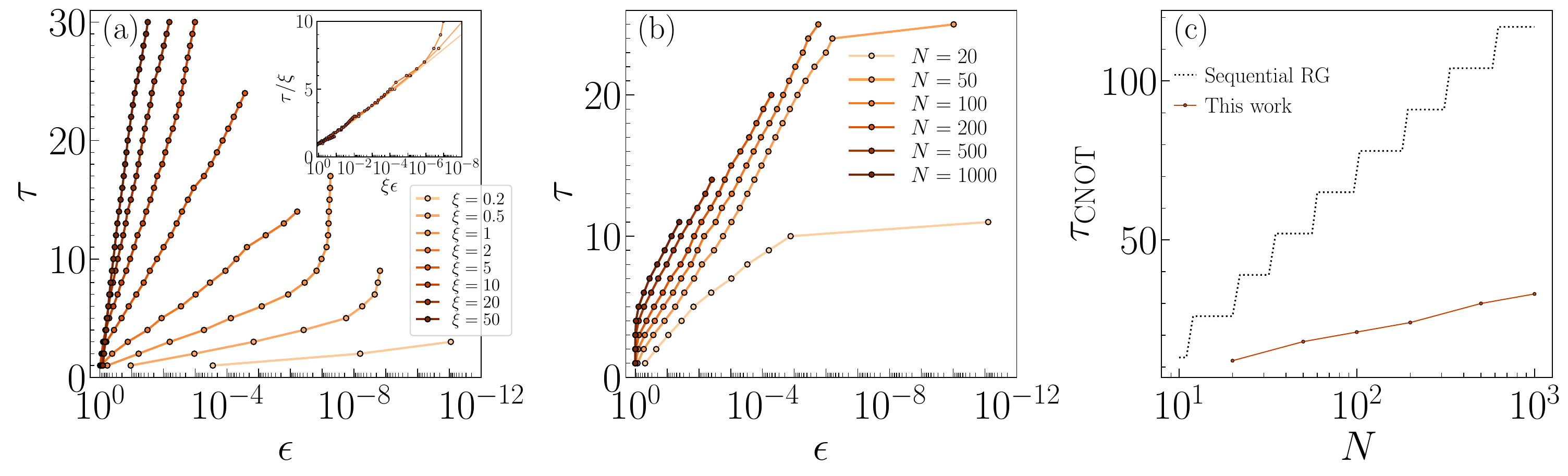}
    \caption{Depth $\tau$ of the brickwork circuit required to prepare the $\chi_{\rm{targ}}=2$ family of MPS with tunable correlation length $\xi$ to global error $\epsilon$. (a) States of $N=100$ sites with different values of $\xi$. Inset shows $\tau/\xi \sim \log(1/\xi\epsilon)$ scaling. (b) States with fixed $\xi\approx4$ and increasing sizes $N$. (c) CNOT depth required to prepare the $\xi=4$ state with a fidelity of $90\%$, compared with the ``Sequential RG" scheme proposed in Ref.~\cite{malz2024preparation}.
    }
    \label{fig:xi_scaling}
\end{figure*}

\textit{Implementation}---
Truncating the prepared MPS $\ket{\psi^{(\tau)}}$ to maximum bond dimension $O(\chi_{\rm{targ}})$ makes the overall computational cost of evaluating the cost function in Eq.~\eqref{eq:cost} $O(\tau N \chi_{\rm{targ}}^3)$. However, it also introduces two major barriers in the computation of its gradient, which is a necessary step in any gradient-based optimization algorithm. First, truncation at a given depth will depend in general on the whole history of the state up to that depth, such that the overlap is no longer linear in each $\{u_i\}$ \cite{SM}. 
Second, the gradient of a cost function involving truncated SVDs is known to be singular in certain conditions \cite{SM}, which makes an accurate computation with finite-differences methods extremely challenging.

We overcome these problems by making use of automatic differentiation (AD) \cite{ADSurvey,liao2019differentiable}, which allows us to obtain the exact gradient, efficiently and at machine precision. Intuitively, AD relies on the idea that any smooth cost function is a composition of elementary functions for which the analytic Jacobian is known and can be computed efficiently at machine precision. Thus, computing the gradient of a cost function reduces to, roughly, multiplying all the Jacobians in the chain rule in order. The efficiency of that contraction then strongly depends on the order, as well as the number of inputs $N_p$ and the number of outputs $N_o$. For a cost function of many inputs and a single output, the reverse order is more efficient, leading to a computational cost of computing \emph{the full} gradient which is, in theory, bounded by $5$ times that of evaluating the cost function \cite{ADSurvey}. The cost is to be compared to the $O(N_p)$ scaling that one obtains with finite differences. We leave the details of the AD implementations in \cite{SM}, where we also show that the singularity in the gradient due to truncated SVDs can be controlled safely.

Finally, we quickly comment on the so-called initialization problem: choosing the gates $\{u_i\}$ at random typically leads to the cost function and its gradient being exponentially small in $N$, meaning the optimizer will be initialized in an almost flat landscape and will take a long time to find local minima. This is just a restatement of the orthogonality catastrophe, which in practice makes variational searches numerically unfeasible already for moderately large values of $N$, unless some warm start is supplied. Here, we get around this problem by adopting the approach proposed in Ref.~\cite{jaderberg2025variationalpreparationnormalmatrix}, which applies to short-range correlated MPS. The idea is to truncate the target MPS to obtain a product state, and using the single-qubit unitaries preparing said state as a depth-$1$ circuit for the original target MPS. The resulting overlap is still exponentially decreasing in $N$, but at a much slower rate, which is enough for our algorithm to work up to $N=300$.

\begin{figure*}
    \centering
    \includegraphics[width=\linewidth]{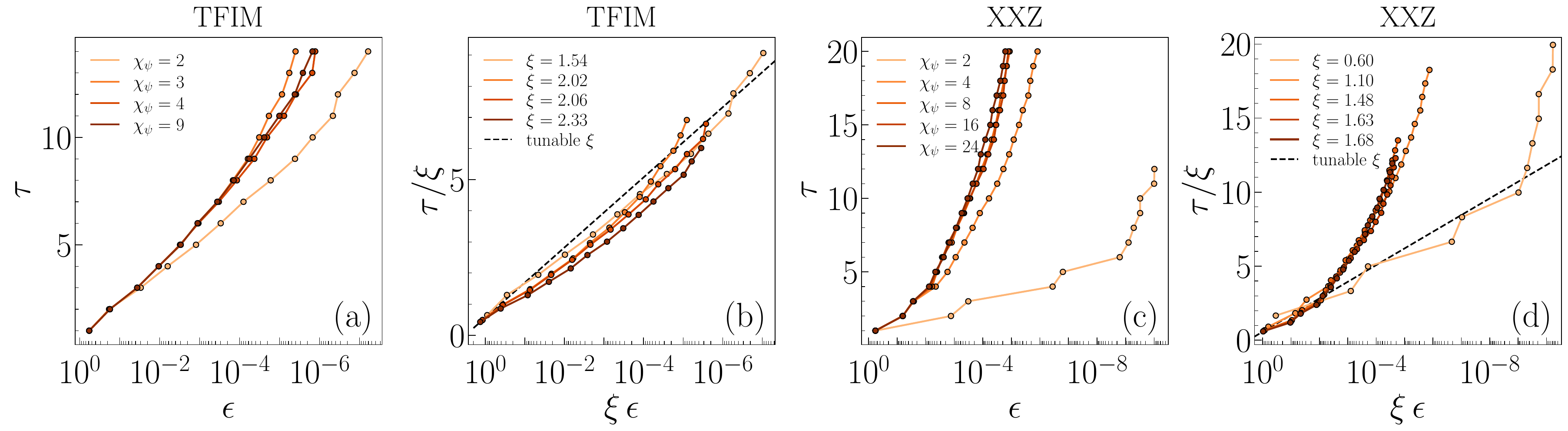}
    \caption{Depth $\tau$ of the brickwork circuit required to prepare the bond dimension $\chi_{\rm{targ}}$ approximation of the original MPS on $N=100$ sites, to global error $\epsilon$. (a) TFIM ground state, with original $\chi_{\mathrm{TFIM}}=9$. (b) Same state, depth and error rescaled by correlation length $\xi$. (c) XXZ ground state, with original $\chi_{\mathrm{XXZ}}=24$. (d) Same state, depth and error rescaled by $\xi$. The dashed lines represent the collapse of the family of tunable $\xi$ shown in the inset of Fig.~\ref{fig:xi_scaling}.}
    \label{fig:scaling_bonddim}
\end{figure*}

\textit{Numerical results}---To showcase our method, we investigate preparation of ground states of the transverse field Ising model (TFIM) and the antiferromagnetic XXZ model with next nearest-neighbour (NNN) interactions, of Hamiltonians $H_{\mathrm{TFIM}}=-\sum_jS^z_jS^z_{j+1}-g\sum_jS^x_j-h\sum_j S^z_j$ and $H_{\mathrm{XXZ}} = \sum_j(S^x_jS^x_{j+1}+S^y_jS^y_{j+1}+\Delta S^z_jS^z_{j+1} + \Delta_2S^z_j S^z_{j+2})-h_s\sum_j(-1)^jS^z_j$ respectively. For the TFIM family, we consider both the non-interacting (free-fermion) $g=0.75, \ h=0$ and chaotic $g=0.75, \ h=0.81$ cases. Similarly, for the XXZ family we consider both $\Delta=2.5, \ \Delta_2=0$ (interacting and integrable) and $\Delta=2.5, \ \Delta_2=1$ (non-integrable). A small staggered magnetization $h_s=0.05$ was added to select one of the two degenerate ground states. All states are prepared using ITensors' DMRG \cite{itensor,itensor-r0.3} with absolute cutoff set to $10^{-12}$ to ensure high accuracy.  The resulting MPS have bond dimensions of $\chi_{\mathrm{TFIM}}=9$, $\chi_{\mathrm{TLFIM}}=4$, $\chi_{\mathrm{XXZ}}=24$ and $\chi_{\mathrm{NNN}}=66$ respectively, independent of the system size $N$. Additionally, we study the class of $\chi_{\rm{targ}}=2$ MPS with tunable correlation length $\xi$ introduced in Ref.~\cite{malz2024preparation}.

Fig.~\ref{fig:ground_states} shows the circuit depths $\tau$ that were needed to reach a state preparation error $\epsilon$ for the MPS representing the TFIM (a--b) and XXZ (c--d) ground states, for increasing values of $N$. Here, the maximum bond dimension during circuit evolution was set to $\chi=20$ for the TFIM ground states, $\chi=24$ for the XXZ ground state and $\chi=48$ for the NNN ground state. 
In all cases, we observe that $\tau$ is a function of $N/\epsilon$, as seen from the data collapse shown in the insets. For the TFIM ground states (a--b), the data appear to be consistent with a $\tau = O(\log(N/\epsilon))$ scaling, as in \cite{SM} we show that the bending observed in (a) for larger depths and in (b) around $\epsilon \approx 10^{-8}$ is an artifact of the chosen convergence criterion. Nonetheless, by definition the depths obtained are upper bounds on the minimal depth that would be needed to reach error $\epsilon$, as even when the optimizer converges it could happen to be converged to a local minimum. Thus our data cannot rule out a $O(\rm{polylog}(N/\epsilon))$ scaling with a small exponent. The same conclusion holds for the XXZ ground states (c--d), where after a short initial transient the curves collapse into an approximately straight line.

We then consider the class of $\chi_{\rm{targ}}=2$ MPS of tunable correlation length $\xi$. Fig.~\ref{fig:xi_scaling}(a) shows the $\tau(\epsilon)$ curves for a series of $N=100$ states with different $\xi$. Here the maximum bond dimension of the circuit is set to $\chi=20$. The inset shows a collapse of the curves when $\tau$ and $\epsilon$ are rescaled by $\xi$ and $\xi^{-1}$ respectively, signaling an overall $\tau\sim \xi\log(1/\xi\epsilon)$ scaling. We also observe bending of the $\xi=0.5$ and $\xi=1$ curves similar to the TFIM, which again can be removed by requiring better convergence~\cite{SM}.
Panel (b) of Fig.~\ref{fig:xi_scaling} shows instead the results for the $\chi_{\rm{targ}}=2$ state of $\xi\approx4$, for increasing $N$. Note that these states can be prepared exactly by a staircase circuit of 2-qubit gates of depth $\approx N/2$, which explains the sudden jump in the error for the $N=20$ and $N=50$ cases. Panel (c) shows a comparison with the ``Sequential RG" construction proposed in Ref.~\cite{malz2024preparation} in the number of CNOT layers $\tau_{\mathrm{CNOT}}$ needed to prepare this state with fidelity $F=(1-\epsilon)^2=0.9$, as a function of $N$. In our case, we use the fact that every two-qubit unitary can be realized with 3 CNOTs, and thus $\tau_{\mathrm{CNOT}}=3\tau$.

Moreover, we investigate the scaling of the circuit depth with the bond dimension $\chi_{\rm{targ}}$ of the target MPS. We consider the $N=100$ ground states of TFIM and XXZ models, of bond dimensions $\chi_{\mathrm{TFIM}}=9$ and $\chi_{\mathrm{XXZ}}=24$, and compress them to smaller bond dimensions $\chi_{\rm{targ}}$ via a SVD sweep on all bonds. Figs.~\ref{fig:scaling_bonddim}(a) and (c) show the circuit depth $\tau$ needed to reach error $\epsilon$ for TFIM (a--b) and XXZ (c--d). The curves quickly converge to the original bond dimension ones as $\chi_{\rm{targ}}$ is increased. Moreover, in panels (b) and (d) we plot the same data with $\tau$ and $\epsilon$ rescaled by $\xi$ (note that truncating a MPS changes its correlation length, which has to be recomputed for each state). For the TFIM model all the curves acquire the same slope, again consistent with a $\tau = O(\xi~\rm{polylog}(1/\xi \epsilon))$ scaling, indicating that any difference in the scaling between the different $\chi_{\rm{targ}}$ states has to be attributed to the correlation length. The reference dashed line corresponds to a fit of the collapse of the $\tau/\xi$ against $\xi\epsilon$ curves for the family of tunable correlation length $\xi$ shown in the inset of Fig.~\ref{fig:xi_scaling}, which appears to agree with the Ising family too. For the XXZ model, the curves corresponding to $\chi_{\rm{targ}}>2$ collapse onto a single line for larger values of $\tau/\xi$, with a slope that is clearly greater than the one associated with the tunable $\xi$ and Ising families. The latter is instead reached only in the $\chi_{\rm{targ}}=2$ case. 

We note that none of the reported errors $\epsilon$ change within significant digits when the optimized circuits are re-applied to the initial product state with a larger bond dimension, confirming that the total truncated weight is small compared to $\epsilon$.

Finally, in~\cite{SM} we carry out additional numerical tests to better assess the capabilities of our algorithm. We investigate typical wall-time costs and the number of iterations needed to reach error $\epsilon$, which was found to be approximately $(N/\epsilon)^p, \ p\lesssim 1$, thus completing the runtime analysis of the algorithm. Moreover, we analyze the growth of the entanglement entropy during the state preparation circuits, showing that intermediate states remain efficiently approximated by MPS of small bond dimension.
Furthermore, we compare our approach, based on updating all gates simultaneously, with a sweeping algorithm in which each gate is optimized with the Evenbly--Vidal method~\cite{EvenblyVidal}. Specifially, we carry out a systematic comparison for the $\chi_{\rm targ}=2$ $\xi=1$ MPS state at $N=100$. Using a hard cutoff in the bond dimension, as employed in recent truncation-heavy algorithms~\cite{szoldra2026scalablepreparation,hasselgren2026breaking}, a full sweep, which updates every gate once, has a cost comparable to a single variational step of our algorithm. Although the sweeping algorithm makes faster progress in the first few iterations, we find that it converges significantly more slowly overall. At small depths, reaching errors comparable to the simultaneous optimization takes 5--10 times longer in wall time, while at larger depths sweeping stalls at a larger error even after $2.5\times 10^5$ full sweeps (almost 100 times more than the simultaneous optimization). Since this gap grows with depth, we expect the advantage of the simultaneous optimization to be even larger for the ground states considered above, which require deeper circuits\footnote{We note that also for entanglement renormalization, gradient-based simultaneous optimization was found to converge faster then sweeping-based methods~\cite{hauru2021riemannian}.}.

\textit{Conclusions and outlook}---
We propose a method that combines MPS compression techniques with automatic differentiation to drastically improve optimization-based methods for finding local quantum circuits that prepare ground states of gapped many-body Hamiltonians. We find that it converges significantly faster and to lower errors than comparable sweeping algorithm, and enables reaching beyond state-of-the-art fidelities on system sizes up to $N=300$. For this class of states, our algorithm finds circuits that achieve accuracy $\epsilon$ at a depth $\tau = O(\xi~\rm{polylog}(N/\xi\epsilon))$, i.e.~linear in the correlation length $\xi$ and polylogarithmic in $N/\epsilon$, with a prefactor independent of the bond dimension of the target MPS, in a number of iterations scaling with a power law in $N/\epsilon$.

While we have focused on generic shallow circuits, the flexibility of AD makes it easy to tackle several future directions. For example, in neutral-atom platforms it is desirable to limit local control~\cite{Cesa2023Universal}; this can be accommodated by restricting the variational ansatz, e.g.~to symmetric two-qubit gates that are uniform across layers. One could also optimize noise-aware cost functions, targeting the preparation of mixed states on specific noisy devices.

The method also generalizes directly to translationally invariant MPS in the thermodynamic limit, where the reduced number of variational parameters could give access to deeper circuits and a more precise determination of the depth--error scaling. With minimal modifications, it can also compile shallow circuits approximating global unitaries, such as short-time or Floquet evolution under local Hamiltonians. Moreover, since it is not restricted to shallow depths, our algorithm can be used to study circuit-based complexity measures in many-body physics: the cost function itself provides upper bounds on geometric entanglement measures~\cite{Bravyi2025entanglement}.

\textit{Code}---We make use of the Julia packages ITensors, OptimKit, Zygote, ChainRulesCore, and MatrixAlgebraKit. The full code will be available upon publication.

\textit{AI disclosure}---The authors acknowledge use of Claude Opus 5.5 for assistance with the code and supplementary material.

\textit{Acknowledgements}---We thank Lorenzo Piroli and Xhek Turkeshi for useful discussions. RC acknowledges support from DFG
Emmy Noether Programme proposal “Digital Quantum Matter Out-of-Equilibrium” No. 560726973. The work of DAK was funded by the European Union
(ERC, QUANTHEM, 101114881). Views and opinions expressed are however those of the
author(s) only and do not necessarily reflect those of the European Union or the European
Research Council Executive Agency. Neither the European Union nor the granting authority can be held responsible for them.



	\let\oldaddcontentsline\addcontentsline%
	\renewcommand{\addcontentsline}[3]{}%
	
\bibliographystyle{apsrev4-2}
\bibliography{bibliography}
	\let\addcontentsline\oldaddcontentsline%

\onecolumngrid
\newpage

\appendix
\setcounter{equation}{0}
\setcounter{figure}{0}
\renewcommand{\thetable}{S\arabic{table}}
\renewcommand{\theequation}{S\thesection.\arabic{equation}}
\renewcommand{\thefigure}{S\arabic{figure}}

\setcounter{figure}{0}

\setcounter{secnumdepth}{2}

\begin{center}
    {\Large \bf Supplemental Material}
\end{center}

Here we provide additional details on the results stated in the main text.

\tableofcontents
\section{Lower bound for depth-scaling}
Here we recall some standard light-cone arguments to show that the depth required to prepare a SRC state is lower bounded as
\begin{equation}
    \tau\ \gtrsim\ \frac{\xi}{4}\,\log\frac{N}{\xi\,\epsilon}.
\end{equation}
In the following derivation, we use the trace distance
\begin{equation}
    T = \sqrt{1-|\braket{\psi|\psi^{(\tau)}}|^2}
\end{equation}
and then we replace in the end $T^2\approx 2\epsilon$, with $\epsilon$ from Eq.~\eqref{eq:trace_fid}.

Consider observables $O_k$ and $O_l$ at sites $k$ and $l$. For simplicity, we consider observables with support strictly on one site. Due to the geometric light cones, in the state prepared by the circuit 
\begin{equation}
    C_{\psi^{(\tau)}}(r) = \braket{\psi^{(\tau)}|O_k O_l|\psi^{(\tau)}} - \braket{\psi^{(\tau)}|O_k |\psi^{(\tau)}}\braket{\psi^{(\tau)}|O_l|\psi^{(\tau)}} = 0 \, \rm{if} \,\mathrm{r\geq 2\tau}.
\end{equation}
For the SRC target state we have 
\begin{equation}
    C_{\psi}(r) \geq c \exp(-r/\xi)
\end{equation}
From the inequality
\begin{equation}
    |\braket{O}_{\psi} - \braket{O}_{\psi^{(\tau)}}|\leq 2 \|O\|_{\infty} T
\end{equation}
we get, for $\|O\|_{\infty} \leq 1$,
\begin{align}
    6T &\geq c \exp\left(- \frac{2\tau}{\xi}\right) \\
   \Rightarrow \tau &\geq \frac{\xi}{2}\log\left(\frac{1}{T}\right) + O(\xi)
\end{align}
The factor $6$ arises because we apply the inequality to all factors of the connected correlation function.
To get a dependence on the system size $N$, consider $M$ blocks $X_i$ of size  $2\tau$ and separated by a distance $g$, so that $M = \frac{N}{2\tau +g}$. For the state $\sigma = \ket{\psi^{(\tau)}} \bra{\psi^{(\tau)}}  $ prepared by the circuit we have for the reduced state on $X = \cup_i X_i$
\begin{equation}
    \sigma_X = \otimes \sigma_{X_i},
\end{equation}
while for the target state $\rho = \ket{\psi} \bra{\psi}  $ this hold approximately (by clustering of correlation functions)
\begin{equation}
    \|\rho_X -  \otimes \rho_{X_i}\| \leq M C(g)\exp(-g/\xi)  =: \eta,
\end{equation}
where $C(g)$ does not depend on $N$. The Uhlmann fidelity $\mathcal{F}$ cannot decrease under partial trace, and it is
multiplicative on products, so
\begin{equation}
    \sqrt{1-T^2}=|\braket{\psi|\psi^{(\tau)}}|\ \le\ \mathcal{F}(\rho_X,\sigma_X)\ \le\ \prod_{i=1}^M\mathcal{F}(\rho_{X_i},\sigma_{X_i})+O(\sqrt\eta)\,.
\end{equation}
On each block, the above argument gives a trace distance
$T_i\ge C_{\psi}(2\tau)/6$ between the marginals. By the Fuchs--van de Graaf inequality
$\mathcal{F}(\rho_{X_i},\sigma_{X_i})\le\sqrt{1-T_i^2}$. Choosing $g\simeq\xi\log(M/T^4)$ so that
$\sqrt\eta\ll T^2$, we obtain
\begin{equation}
    1-T^2\ \lesssim\ \prod_{i=1}^M(1-T_i^2)\ \le\ \exp\!\Big(-\sum_iT_i^2\Big),
    \qquad\text{hence}\qquad
    T^2\ \gtrsim\ \sum_{i=1}^MT_i^2\ \ge\ \frac{M c^2}{36}\,e^{-4\tau/\xi}
\end{equation}
when the right-hand side is small. The squared trace distance is therefore extensive. Inserting $M = N/(2\tau+g)$ and taking the logarithm gives the implicit bound
\begin{equation}
    \tau\ \geq\ \frac{\xi}{4}\left[\log\frac{N}{T^2} - \log(2\tau+g)\right] + O(\xi).
\end{equation}
This can be solved self-consistently. Either $\tau \geq \frac{\xi}{4}\log\frac{N}{T^2}$, in which case we are done, or $\tau < \frac{\xi}{4}\log\frac{N}{T^2}$. In the latter case, since $g\simeq\xi\log(M/T^4) \leq 2\xi\log(N/T^2)$, we have $2\tau + g = O\big(\xi\log\frac{N}{T^2}\big)$ and therefore $\log(2\tau+g) = \log\xi + O\big(\log\log\frac{N}{T^2}\big)$. Inserting this back, we obtain
\begin{equation}
    \tau\ \gtrsim\ \frac{\xi}{4}\,\log\frac{N}{\xi\,T^2}\,,
\end{equation}
up to $O(\xi)$ and $O\big(\xi\log\log\frac{N}{T^2}\big)$ corrections. Finally, for small $\epsilon$ we have $T^2 \approx 2\epsilon$, so that
\begin{equation}
    \tau\ \gtrsim\ \frac{\xi}{4}\,\log\frac{N}{\xi\,\epsilon}.
\end{equation}
\section{Correlation length in MPS}

A key object of MPS is the transfer matrix, which is defined by
\begin{equation}
	\mathbb{E}_k = \sum_{i=1}^d (A_k^i)^{\ast}\otimes A_k^i\,.
\end{equation}
We arrange the open indices such that it is a $\chi_{k-1}^2\times \chi_k^2$ matrix. The transfer matrix allows us to introduce the concept of correlation length in a precise way, as we first discuss for a special class of TI MPS (in this case, the transfer matrix is the same for all $k$, $\mathbb{E}_k = \mathbb{E}$). 

To this end, we first define normal tensors. A tensor $A$ is called normal, if $(i)$ it is irreducible, \emph{i.e.}  the $A^i$ have
no common nontrivial invariant subspace, and $(ii)$ $\mathbb{E} $
has a unique largest eigenvalue $\lambda_1=1$ and no other eigenvalue with the same magnitude. Normal tensors are \emph{typical}, and correspond to MPS with finite correlation length. Indeed, given two observables $O_k$, $O_l$ localized at positions $k$ and $l$, respectively, one has
\begin{equation}
	\bra{\psi}O_kO_l\ket{\psi} = {\rm Tr}(\mathbb{E}^{N-(l-k+1)}\mathbb{E}_{O_k}\mathbb{E}^{l-k-1}\mathbb{E}_{O_l}),
	\label{eq:corrfunc}
\end{equation}
where we defined
\begin{equation}
	\mathbb{E}_{O_k} = \sum_{i,j=1}^d (O_k)_{ij}(A^i)^{\ast} \otimes A^j\,.
\end{equation}
After a singular value decomposition, the transfer matrix can be rewritten as $\mathbb{E}=\sum_i \lambda_i \ket{R_i}\bra{L_i}$, where $\ket{R_i} (\ket{L_i})$ is the $i$-th right (left) eigenvector of $\mathbb{E}$, and the singular values are ordered as $\lambda_1\geq\lambda_2\geq \ldots \geq \lambda_{D^2}$, with $\lambda_1=1$. For a normal tensor, $\lambda_2<1$, and so
\begin{equation}
	\bra{\psi}O_{k}O_{l}\ket{\psi} \underset{|l-k|>>1}{\sim} c_1\ + c_2e^{-|l-k+1|/\xi}\,,
\end{equation}
where $c_1 = \bra{\psi}O_k\ket{\psi}\bra{\psi}O_l\ket{\psi}$.
Eq.~\eqref{eq:cluster}, which is sometimes referred to as the \emph{cluster property}, expresses the fact that connected correlation functions in the MPS $\ket{\psi_{\rm{targ}}}$ decay exponentially with the distance. The value $\xi = -1/\log(\lambda_2)$ is then called the correlation length of the TI MPS. Note that, without the normality condition, MPS may display infinite correlation length, a simple example being the GHZ state~\cite{greenberger1989bell}. 

The definition of correlation length can be extended to generic (\emph{i.e.} non TI) MPS, see e.g.~\cite{malz2024preparation,haag2023typical}. To do this, it is convenient to introduce the concept of blocking. Given an MPS with tensor $\{A_k^i\}$, one can construct a new tensor by grouping (blocking) $q$ consecutive sites, such that the corresponding matrices are obtained by the product $B_k^i=A_k^{i_1}\cdots A_{q-1}^{i_q}$, where $i$ denotes all possible sets of indices $\{i_1,\ldots i_q\}$. The new tensor $B$ has physical dimension $d^q$, the same bond dimension $\chi$ and transfer matrix $\mathbb{E}^{B}_k=\mathbb{E}^{A}_{k}\cdots \mathbb{E}^{A}_{k+q-1}$. Then, we say that a MPS has finite correlation length $\xi$ if, for $q$ sufficiently large and all $k$, $\mathbb{E}^{B}_k\simeq \ket{R_i}\bra{L_i}+\Delta$, where $||\Delta||_\infty\leq C(q) e^{-q/\xi}$, with the function $C(q)$ growing at most polynomially in $q$~\cite{piroli2021quantum,malz2024preparation}. This definition guarantees that the cluster property~\eqref{eq:cluster} is satisfied. 

In practice, we extract the correlation length of a MPS with open boundary conditions from the second eigenvalue of the bulk transfer matrix, after fixing the gauge of the MPS such that (a) all tensors are left isometries (left-canonical form) and (b) the bulk unit cell is explicitly TI. Note that the second step is needed since the left-canonical form only fixes the tensors up to arbitrary unitary rotations of the bond spaces $A_k^{i} \to U_{k-1}^\dagger A_k^{i} U_k$, which in the absence of TI can be different between bonds~\cite{white2026sitebasis}, thus making the eigenvalues of the transfer matrix gauge-dependent. This is what usually happens for MPS obtained with DMRG, where each bond basis has arbitrary rotations due to local SVDs.

We can solve this problem numerically in the following way. We write bulk tensors $A_k^{i} = V_{k-1}^\dagger A^{i} V_k$, with $A^{i}$ a uniform tensor and $V_k$ unitaries that change from bond to bond. Then for two neighboring tensors for example we must have $A^{i}=V_{k-1} A_k^{i} V_{k}^\dagger = V_{k} A_{k+1}^{i} V_{k+1}^\dagger$, that is, there must be two unitaries $P, Q$ such that $A_{k+1}^{i}=PA_k^{i}Q$, with $P=V_{k}^\dagger V_{k-1}$ and $Q=V_{k}^\dagger V_{k+1}$. We thus determine $P$ and $Q$ numerically by variational minimization of the cost function
$\sum_i\|A_{k+1}^{{i}} - P A_k^{i} Q\|^2/\sum_i\|A_{k+1}^{i}\|^2$ over the space of two unitaries $\mathrm{U}(\chi)\times\mathrm{U}(\chi)$. Then, $\tilde A^{i}\equiv A_k^{i}P=V_{k-1}^\dagger A^{i} V_{k-1}$ is still left-canonical, and its transfer matrix
$\mathbb{E} = \sum_i (\tilde A^{i})^{\ast}\otimes\tilde A^{i}$ has a gauge-invariant spectrum with leading eigenvalue $\lambda_1 = 1$. The correlation length is then $\xi = -1/\ln|\lambda_2|$. We tested this approach on the family of tunable correlation length $\xi$, obtaining agreement with the theoretical value in all cases. Note that the above procedure immediately generalizes to few-sites unit cells, which are needed for example for the XXZ states.

\section{Additional numerical tests}

\begin{figure}
    \centering
    \includegraphics[width=\linewidth]{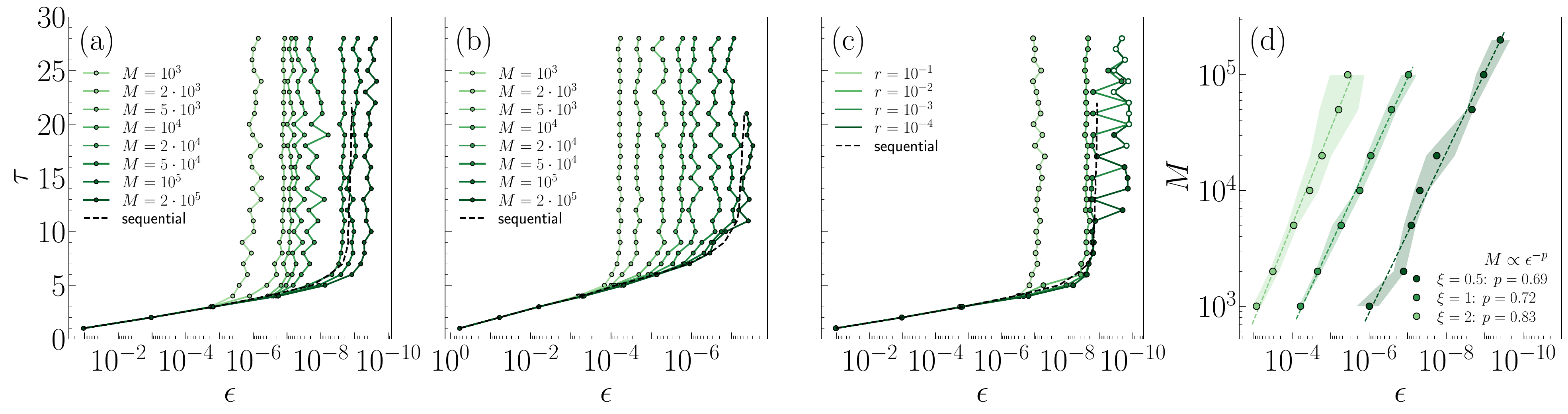}
    \caption{Convergence and wall time analysis for the preparation of the $\chi_{\rm{targ}}=2$ states of tunable correlation length $\xi$. (a) Depth $\tau$ and the corresponding reached error $\epsilon$ for different number of L-BFGS iterations $M$ for the $\xi=1$ state. (b) Same curves for the $\xi=0.5$ state. (c) Errors at which the different $\tau$ runs stop when requiring a relative change in the cost function lower than $r$ over $1000$ iterations. Empty markers correspond to runs that never stop according to this criterion for the chosen value of $r$. The dashed lines correspond to the sequential runs of Fig.~\ref{fig:xi_scaling}. (d): Median number of iterations needed to reach error $\epsilon$, taken over a range of depths $\tau\in[10,28]$. The bands correspond to the minimum and maximum error reached at a given $M$ from the circuit depths in said range.}
    \label{fig:convergence_xi}
\end{figure}

The algorithm proposed in the main text proceeds sequentially in the depth: each new circuit optimization starts from the circuit found at the previous depth, plus a layer of random two-qubit unitaries close to the identity. A convergence check is performed every $\texttt{n\_checkpoint}=1000$ steps, and the optimization of the circuit at a given depth ends if the relative decrease of the state preparation error over the last window is below $\texttt{err\_reltol}=10^{-3}$.

In the following, we will consider a different way of using this algorithm, namely in parallel over depth: each depth-$\tau$ optimization starts from the depth-$1$ warm start plus $\tau-1$ layers of identities. This allows us to carry out optimization of the circuits corresponding to multiple depths in parallel for as long as possible, storing the history of both the cost function and its gradient in the process, and perform rigorous convergence analysis. As it turns out, the sequential circuit with its convergence criterion represents a useful tradeoff between computational time and state preparation accuracy.

All the optimizations are carried out with the gradient-based L-BFGS method, provided by the Julia package OptimKit.

\subsection{Convergence analysis and iteration budget}

\begin{figure}
    \centering
    \includegraphics[width=\linewidth]{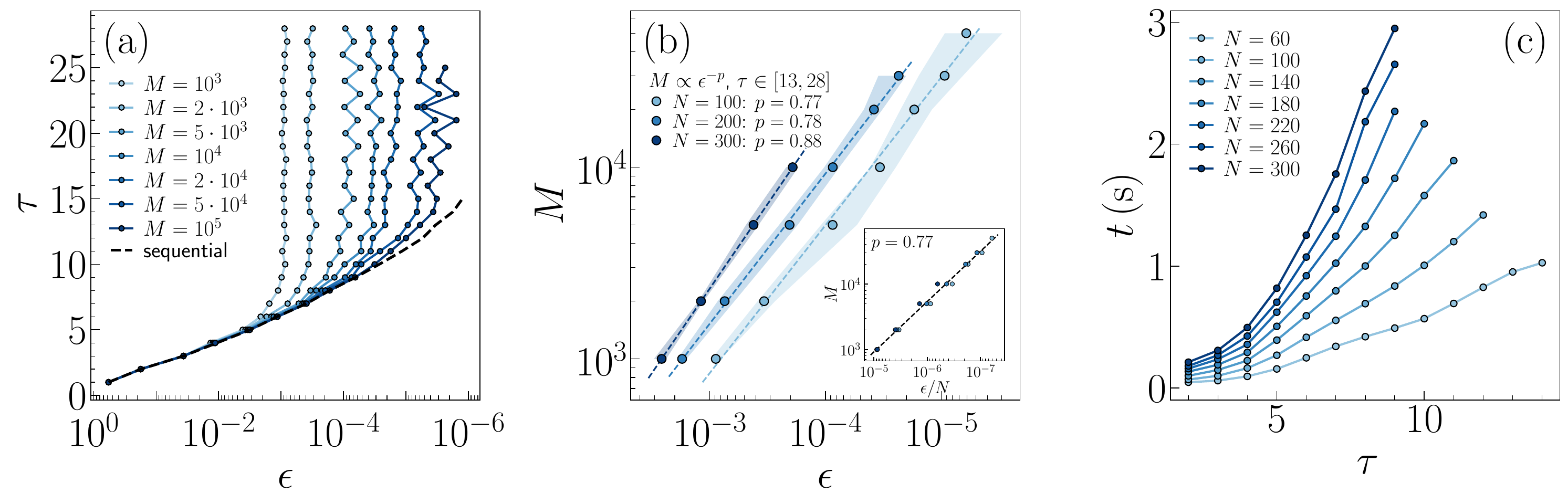}
    \includegraphics[width=\linewidth]{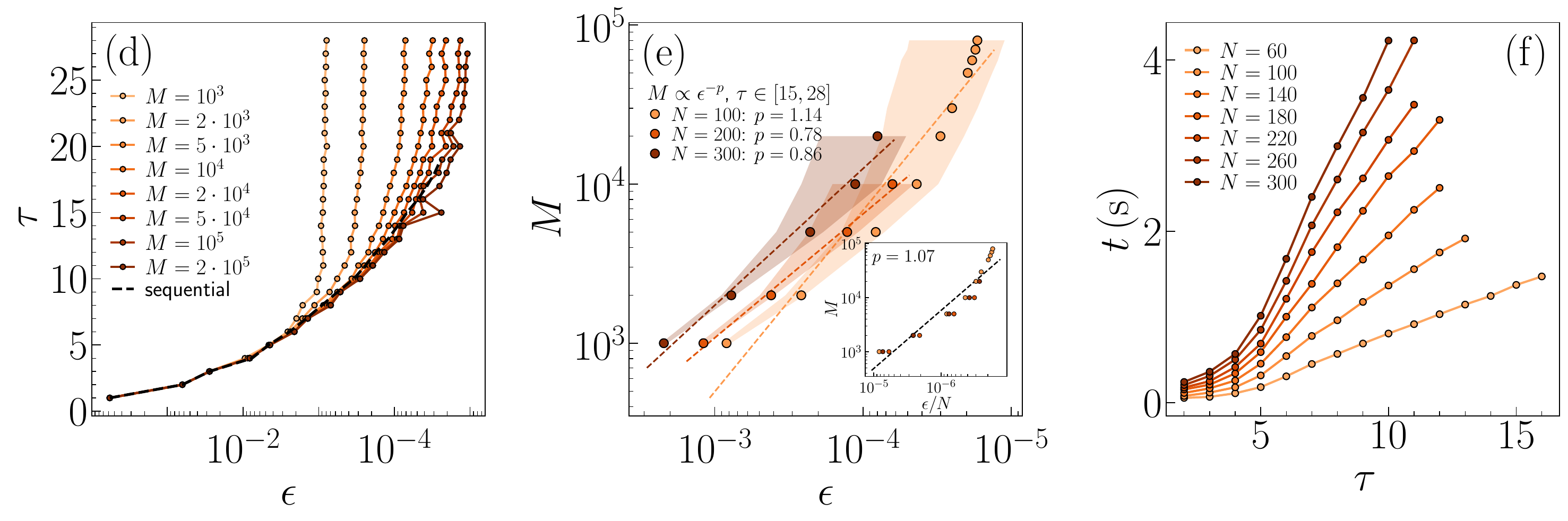}
    \caption{Convergence and wall time analysis for the preparation of the ground states of TFIM (top) and XXZ model (bottom). (a) and (d): depth $\tau$ and the corresponding reached error $\epsilon$ for different number of L-BFGS iterations $M$. The dashed lines correspond to the sequential runs of Fig.~\ref{fig:ground_states}. (b) and (d): Median number of iterations needed to reach error $\epsilon$, taken over a range of depths $\tau\in[\tau_{\mathrm{min}}, \tau_{\mathrm{max}}]$. The bands correspond to the minimum and maximum error reached at a given $M$ from the circuit depths in said range. (c) and (f): wall time needed for a single iteration of L-BFGS for the sequential runs shown in Fig.~\ref{fig:ground_states}.}
    \label{fig:convergence_groundstates}
\end{figure}

We first consider the $\chi=2$ family of correlation lengths $\xi=0.5$ and $\xi=1.0$ on $N=100$ qubits, which displayed a saturation effect when using the sequential approach, as shown in Fig 2(a) of the main text. Fig.~\ref{fig:convergence_xi} (a) shows the depth $\tau$ required to reach error $\epsilon$ for increasing number of iterations $M$. The dashed lines correspond to the sequential result. The panels show both the minimum error that can be reached at a given depth, and the number of iterations that one needs to spend to saturate that error. Note that this quantity doesn't seem to depend on the depth $\tau$, which only sets the saturation error. For large enough $M$, the obtained curves get through the bending observed in the sequential runs. The latter were stopped when the relative change in the cost function fell below a value of $r=10^{-3}$ over a window of 1000 iterations, which implies that this convergence criterion introduces an absolute, model-dependent scale that must be lowered to reach higher accuracies. This idea is investigated in Fig.~\ref{fig:convergence_xi}(c), where we analyze the saved $\xi=0.5$ parallel runs and check the value of the cost function every $\texttt{n\_checkpoint}=1000$ steps, mimicking the convergence check of the sequential runs; if the relative change over this window is less than a value $r$, the reached value of $\epsilon$ is plotted in panel (c). The process is repeated for multiple values of $r$. Empty dots correspond to runs where the specified relative change was never reached, and the run stopped by reaching a maximum number of iterations. The results motivate our choice of $r=10^{-3}$, as it appears that already for $r=10^{-4}$ the convergence check never enters. 
Finally, panel (d) shows the median number of iterations $M$ required to reach error $\epsilon$ for $\xi=0.5, 1, 2$. The median is taken over depths $\tau$ large enough to show the behaviour far from saturation. The three cases seem to show similar sublinear (power-law) scaling in $1/\epsilon$.

For completeness, in Fig.~\ref{fig:convergence_groundstates} we report the convergence results for the ground states of the TFIM (a--c) and XXZ Hamiltonians (d-f). Panels (a) and (d) show the circuit depths $\tau$ needed to reach error $\epsilon$ on $N=100$ qubits for increasing number of iterations $M$, while panels (b) and (e) report the median number of iterations needed to reach a given error for multiple system sizes $N$, taken over depths $\tau\in[13,28]$ (ising) and $\tau\in[15,28]$ (xxz). The bands represent the minimum and maximum values reached at fixed $M$ by said depths. The insets plot the curves against $\epsilon/N$, showing an approximate collapse onto a single $M\propto(N/\epsilon)^p$ curve for the Ising model. Finally, panels (c) and (f) show the average wall time (in seconds) required for a single iteration of L-BFGS for the sequential runs of Fig.~\ref{fig:ground_states}. While the absolute value clearly depends on the specifics of the hardware on which these were run, the linear scaling in $\tau$ and $N$ after the maximum bond dimension is reached (which happens at depth $5$ for both states) is universal.

\begin{figure}
    \centering
    \includegraphics[width=\linewidth]{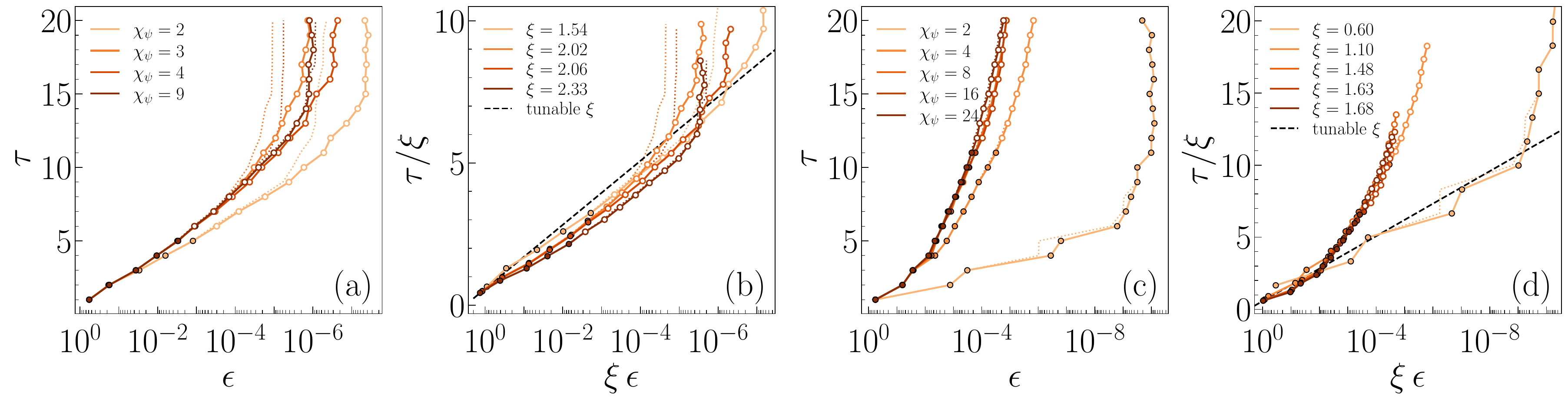}
    \caption{Effects of refining sequential runs in parallel over depths. Dashed lines correspond to sequential runs that stopped with the $r=10^{-3}$ convergence criterion. Solid lines represent the curves of Fig.~\ref{fig:scaling_bonddim}, obtained by continuing the optimization for each depth from the sequential run result. Filled markers correspond to runs whose gradient norm fell below $10^{-8}$, reaching a local minimum.}
    \label{fig:bond_dimension_dependence_convergence}
\end{figure}

Finally, in Fig.~\ref{fig:bond_dimension_dependence_convergence} we show how the curves of Fig.~\ref{fig:scaling_bonddim} are obtained by taking sequential runs (dashed lines) stopped with the $r=10^{-3}$ criterion and refining them in parallel over depths until either the desired error is reached or the optimizer cannot make any improvement, which usually happens when the gradient norm falls below $10^{-8}$, corresponding to a local minimum (filled markers). Empty markers correspond to runs that are still slowly improving.

\subsection{Optimization landscape}
\label{app:hessian}

\begin{figure}
    \centering
    \includegraphics[width=0.7\linewidth]{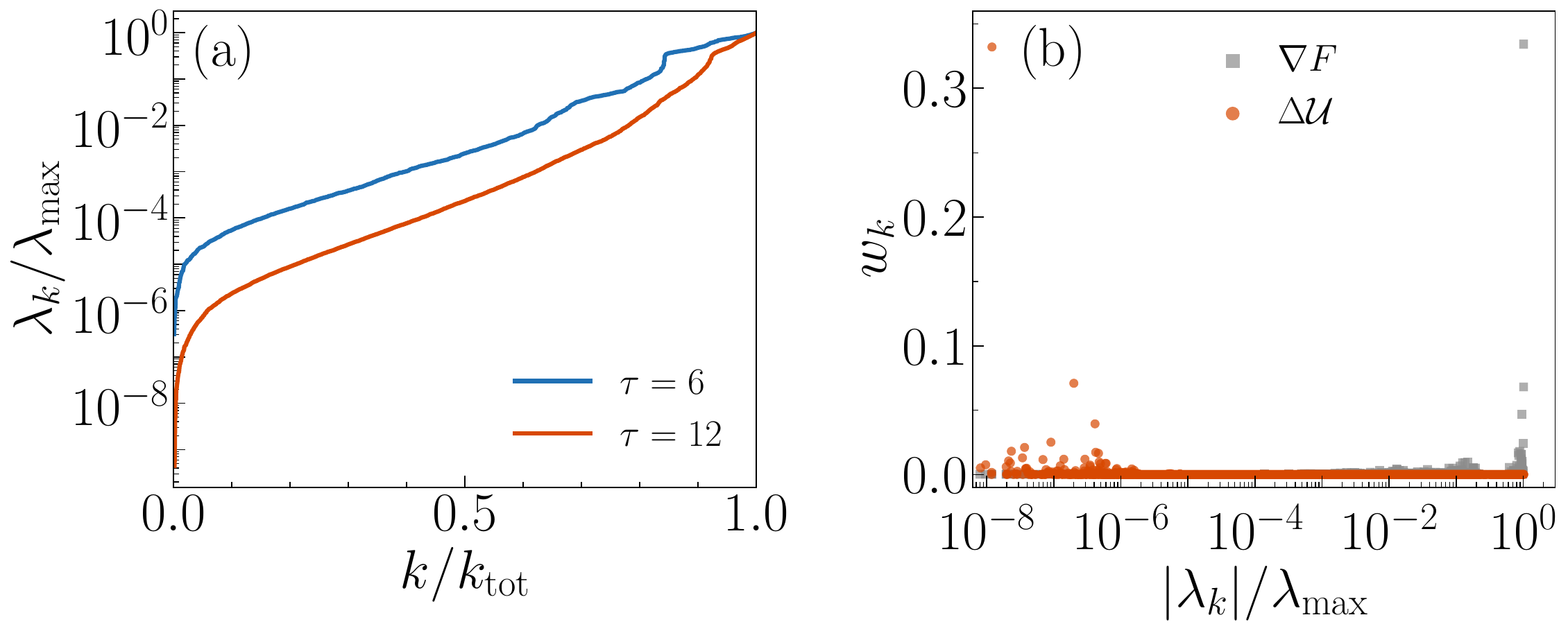}
    \caption{Hessian of the cost function, Eq.~\eqref{eq:cost}, for the circuits preparing the $\Delta = 2.5$ XXZ ground
    state on $N = 100$ sites, at depths $\tau = 6$ and $\tau = 12$. (a) Hessian eigenvalues $\lambda_k$ in increasing order, normalized by the largest one, against their position $k$ divided by the total number $k_{\rm tot}$ of non-zero eigenvalues. (b) Weights $w_k = \langle h_k, x\rangle^2/\|x\|^2$ of the Hessian eigenvectors $h_k$ in the gradient $x = \nabla F$ (grey squares) and in the displacement after 2000 L-BFGS iterations $x = \Delta\mathcal{U}$ (orange circles) against the corresponding eigenvalue $|\lambda_k|/\lambda_{\max}$, for the $\tau=12$ circuit. The gradient lies almost entirely along the strong curvature directions, while the displacement lies along the softest ones.}
    \label{fig:hessian}
\end{figure}

Here we investigate the slow convergence of the optimizer at larger depths by studying the optimization landscape of the cost function. Essentially, the L-BFGS algorithm we use works by approximating the inverse Hessian by a scaled identity plus a rank-$2m$ correction constructed from the last $m$ steps and gradient evaluations. In our optimizations we typically set $m$ to 5--20 depending on the state, with increased rank meaning additional memory overhead. This approximation is used to rescale the gradient, such that the optimizer can take long steps along small curvature directions and short steps along large curvature ones, enabling fast convergence to local minima for well-behaved cost functions. However, this only works if the inverse Hessian can be approximated accurately enough by this form. That is, if most of its eigenvalues share a common scale (that can be represented by the scaled identity) with only a few outliers, such as small eigenvalues separated from the rest of the spectrum by a gap, that the low-rank correction can learn.

To investigate this, we compute the Hessian of the cost function in Eq.~\eqref{eq:cost} of two different circuits preparing the $\Delta=2.5$ XXZ ground state on $N=100$ sites, namely the $\tau=6$ that converged to a local minimum ($|\nabla F| < 10^{-8}$) and the $\tau=12$ that, as of the last iteration, is still slowly improving ($|\nabla F| \simeq 6\times10^{-6}$). The Hessian is computed with central finite differences of the Riemannian gradient. Fig.~\ref{fig:hessian}(a) shows the Hessian eigenvalues in increasing order of magnitude, normalized by the maximum eigenvalue. The x-axis is the position $k$ of the eigenvalue $\lambda_k$, rescaled by the total number of non-zero eigenvalues $k_{\rm tot}$. In both cases the eigenvalues span several orders of magnitude almost uniformly, with no gap, so that L-BFGS cannot build an accurate approximation of the inverse Hessian and converges slowly. At $\tau=6$ it still reaches convergence after $2\times10^4$ iterations, but at $\tau=12$ the spectrum extends two orders of magnitude lower, and the gradient tolerance is not reached even after $2\times 10^5$ iterations. Moreover, this spectrum gives the idea of a "narrow valley" picture, with strong curvature directions representing hard walls and small curvature ones giving an almost flat floor. 

To better understand and motivate this picture, we carry out the following test. We continue the optimization of the $\tau=12$ circuit for 2000 L-BFGS iterations, which leads to a new circuit $\mathcal{U}(\{u_k'\})$. Then, we are interested in computing the displacement vector $\Delta\mathcal{U}$, intuitively representing the direction along which the optimizer has moved, and comparing it with the direction the gradient points towards. Since the variational space defines a manifold, slightly more care is required to define $\Delta\mathcal{U}$. In the language of differential geometry, a circuit is a point on the product manifold $\mathrm{U}(4)^{n}$ of $n$ two-qubit unitaries, specified by $(u_1,\ldots,u_n)$. To connect two points (circuits) on the manifold we use a shortest-length path, or geodesic, defined by the exponential map $u_k(v,t)=u_k\exp(tv_k)$. Here $v_k$ is an element of the Lie algebra (and thus a tangent vector at the identity) which chooses the direction of the geodesic. Then, our displacement vector $\Delta\mathcal{U}$ is defined by $\Delta\mathcal{U}_k \equiv\log u_k^\dagger u_k'$. Its norm $|\Delta\mathcal{U}|\simeq 0.06$ shows that the optimizer has moved appreciably in these 2000 L-BFGS iterations, but with a relative change in the cost function smaller than $3\times10^{-5}$.

Since both $\Delta\mathcal{U}$ and the gradient of the cost function $\nabla F$ live in the tangent space at $\mathcal{U}$, we can expand them in the basis of eigenvectors $\{h_k\}$ of the Hessian evaluated at $\mathcal{U}$. The squared norms of the (normalized) coefficients in this basis (or weights) are shown in Fig.~\ref{fig:hessian} (b), where we plot them against the magnitude of the corresponding eigenvalues $\lambda_k$. The results show that while the gradient at $\mathcal{U}$ pointed almost entirely along strong curvature directions, the displacement that has effectively happened has been along the soft ones. This is consistent with a narrow valley picture, where the optimizer is stuck bouncing back and forth along the strong curvature directions, while slowly drifting along the almost flat ones. To conclude this section, we note that this is the kind of problem a good preconditioner would solve~\cite{hauru2021riemannian}. We leave the problem of how to design an efficient, physically motivated preconditioner open for future investigations.

\subsection{Truncation cutoff and the singularity of the gradient}

\begin{figure}
    \centering
    \includegraphics[width=0.8\linewidth]{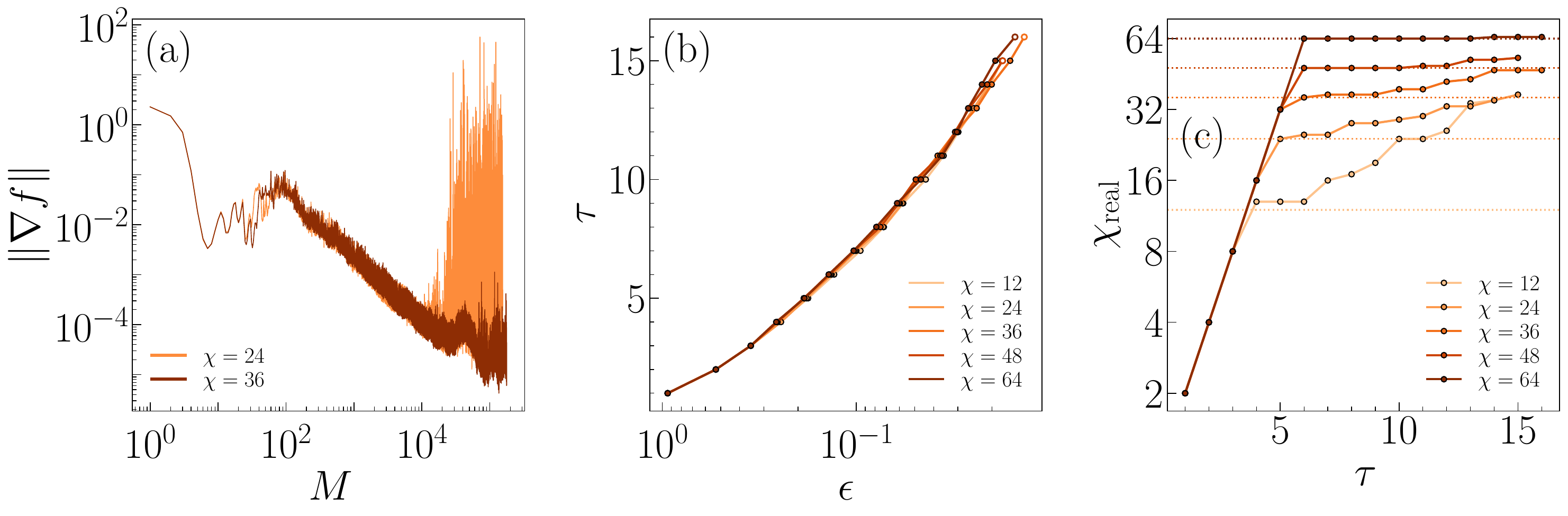}
    \caption{(a) Norm of the gradient of the cost function in Eq.\ref{eq:cost} for the optimization of a depth $\tau=14$ circuit to prepare the ground state of the XXZ model on $N=100$ sites, as a function of the number of iterations $M$, for two values of the maximum intermediate bond dimension $\chi$. The gradient norm diverges when truncation lands between degenerate singular values. (b) Depth $\tau$ needed to prepare the $N=100$ NNN XXZ ground state to error $\epsilon$ for different intermediate bond dimension $\chi$. This value of $\chi$ is typically raised during optimization if degenerate singular values are encountered, leading to a real maximum intermediate bond dimension $\chi_{\mathrm{real}}$ which slightly increases over increasing circuit depths (c).}
    \label{fig:cutoff_scaling}
\end{figure}

The algorithm proposed in the main text requires choosing a maximum bond dimension $\chi$ for the MPS obtained by applying the state preparation circuit to the input product state, at all intermediate depths. One may thus wonder how the error reached at a given depth depends on the choice of this intermediate bond dimension $\chi$. However, this is not an easy problem to address: forcing the bond dimension to a maximum value by truncating singular values via repeated SVD introduces kinks in the cost function, which appear whenever a truncation separates two degenerate singular values. The derivative of the truncated SVD contains terms of the form $1/(s_i-s_j)$, with $s_i \ (s_j)$ being a kept (discarded) singular value, which diverges as $s_i \approx s_j$, causing the optimizer to break. This cuts the optimization landscape into different smooth regions separated by kinks. What we usually observe in practice is that, during the optimization, the optimizer may flow towards such kinks, which means that the minimum of the cost function is found to be on the boundary of the smooth region the optimizer happened to start in. We notice that this happens frequently if the cutoff bond dimension is set too low, indicating that the optimizer is trying to obtain more Schmidt states to lower the total error. Fig.~\ref{fig:cutoff_scaling} (a) shows the norm of the gradient of the cost function during the optimization of a single depth $\tau=14$ circuit for the preparation of the $N=100$ XXZ ground state with $J_z=2.5$, with intermediate bond dimension set to $\chi=24$ and $\chi=36$. The divergence encountered in the $\chi=24$ case is absent in the $\chi=36$ one, giving us a practical recipe to carry out the optimization: once every $500$ iterations (or if the optimization breaks before), we check whether there are gates after which truncation lands inside degenerate singular values, and raise the bond dimension until degeneracy is removed (usually this happens already after including the next singular value). Fig.~\ref{fig:cutoff_scaling} (b) shows three sequential runs to prepare the $N=100$ $\Delta_2=1$ NNN XXZ ground state (represented by an MPS with bond dimension $\chi_{\mathrm{NNN}}=66$) for different nominal intermediate bond dimension $\chi$, while panel (c) displays the actual maximum bond dimension $\chi_{\mathrm{real}}$ reached during the run by the method described before. The $\tau(\epsilon)$ curves qualitatively agree for all the probed values of $\chi$, showing both that a small bond dimension is already sufficient in practice, and that if one accepts slightly increasing the intermediate bond dimension during the optimization the gradient divergence can be avoided.

\subsection{Entanglement entropy growth}

\begin{figure}
    \centering
    \includegraphics[width=\linewidth]{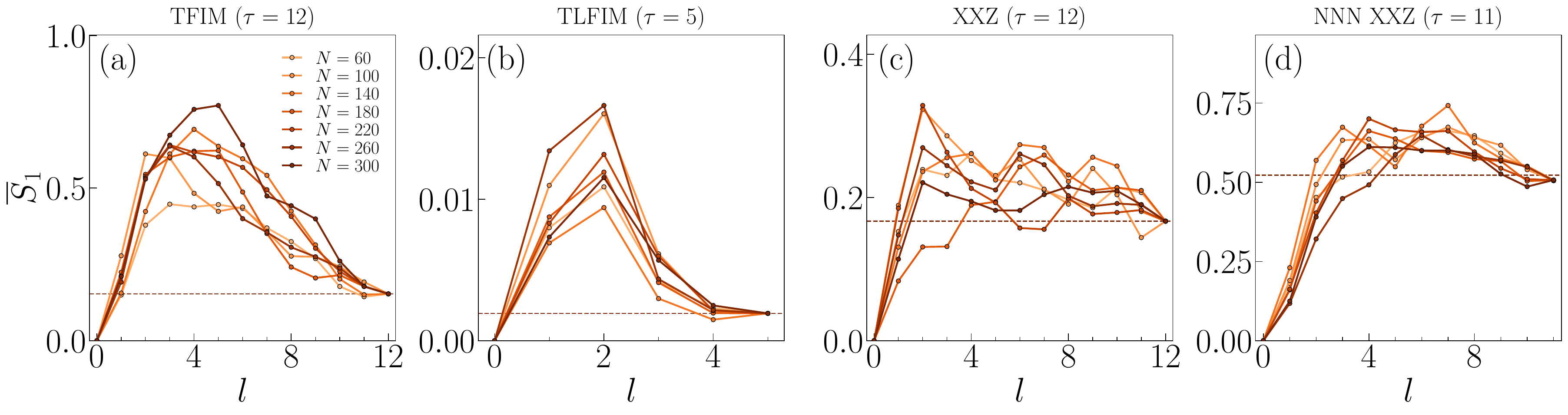}
    \caption{Von Neumann entanglement entropy of the intermediate state after $l$ brickwork layers of the depth-$\tau$ circuits of Fig.~\ref{fig:ground_states}, averaged over $20$ central bonds. Dashed lines correspond to bulk entropies of the target ground states, which are $N$-independent.}
    \label{fig:entropy_growth}
\end{figure}
We investigate here the growth of the entanglement entropy when the state preparation circuit is applied on the initial product state, which determines whether the intermediate states can be efficiently represented by MPS of small bond dimension $\chi$.

Fig.~\ref{fig:entropy_growth} shows the growth of von Neumann entropy $S_1$ and Rényi-$1/2$ entropy with $\alpha=1/2$ after each intermediate layer $l=1,\ldots,\tau$ for the depth-$\tau$ circuits of Fig.~\ref{fig:ground_states}. The entropies are averaged over $20$ bonds in the middle of the chain. The dashed lines correspond to the entropy values of the target ground states $S_\alpha(\ket{\psi_{\rm{targ}}})$, which are independent of $N$. In all models we observe that the circuit first builds more entanglement than needed, reaching a peak at early layers, and then spends the subsequent layers reducing it to its target value. Nonetheless, the peak value is much smaller than $\log(\chi)$, \emph{i.e.} the maximum entanglement entropy of an intermediate state of bond dimension $\chi$, for the values of $\chi=20$ (TFIM), $\chi=24$ (XXZ) and $\chi=48$ (NNN) we imposed. Moreover, for fixed circuit depth $\tau$, and thus for fixed final error per site $\epsilon/N$, the value of the peak appears to depend very mildly with $N$.

\begin{figure}
    \centering
    \includegraphics[width=\linewidth]{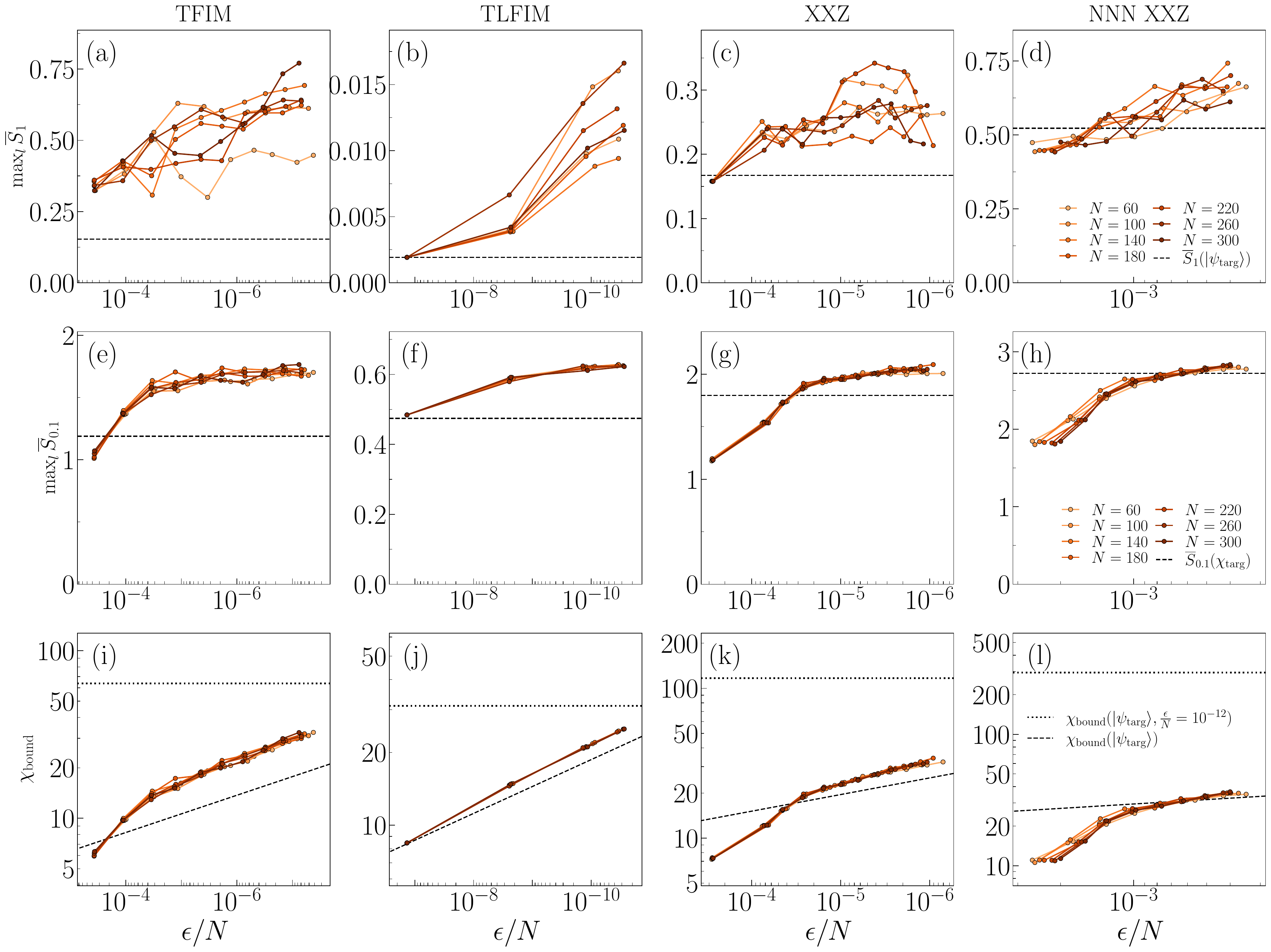}
    \caption{Peak entanglement during the circuit and the bond dimension it implies, for the four models of Fig.~\ref{fig:ground_states}. One point per circuit of depth $\tau$, corrisponding to a given $\epsilon/N$, for increasing values of $N$. (a–d) Maximum over layers of the bulk von Neumann entropy $\overline{S}_1$, averaged over 20 central bonds. Dashed lines are the bulk entropies of the target states, which are $N$-independent. (e–h) Same for the Rényi entropy $\overline{S}_{0.1}$. (i–l) Upper bound on the bond dimension needed to represent the intermediate states to error $\epsilon$, with $\alpha=0.1$. The dashed lines represent the same bound for the target states. The dotted lines are the same bound evaluated at the DMRG precision we used. Its values are 64, 31, 117 and 295 for TFIM, TLFIM, XXZ and NNN XXZ, against bond dimensions 9, 4, 24 and 66 actually reached by DMRG.}
    \label{fig:entropy_scaling}
\end{figure}

To better investigate this dependence, in Fig.~\ref{fig:entropy_scaling} (a--d) we plot the peak values $\max_l \overline{S}_1$ for increasing circuit depths. and thus different $\epsilon/N$. The data is consistent with a $\log(N/\epsilon)$ scaling, with a prefactor that scatters in some non-monotonic way for different $N$ due to the individual circuit realizations. However, what matters for the efficiency of the algorithm is the bond dimension $\chi$ that we have to use to accurately represent the intermediate states. This can be quantified by studying the growth of the Rényi-$\alpha$ entropies with $\alpha<1$, which are more sensitive to the tails of the Schmidt spectrum, which in turn determine if the state can be efficiently approximated with MPS. Namely, the following bound holds~\cite{verstraete2006matrix} 
\begin{equation}
    \chi_{\rm{bound}}(\alpha,S_\alpha,\delta)=(1-\alpha)\,e^{S_\alpha}\,\delta^{-\frac{\alpha}{1-\alpha}},
    \label{eq:chi_bound}
\end{equation}
for $0<\alpha<1$, with $\delta\approx\epsilon/N$. Specifically, for $\chi\geq\chi_{\rm bound}$ an error per site $\epsilon/N$ is guaranteed, but the bound might be loose. 

Panels (e-h) show the peak values of the Rényi-$\alpha$ entropies with $\alpha=0.1$ in the same circuits (and thus the same $\epsilon/N$) of panels (a-d). The curves collapse much better than the von Neumann entropy ones, which implies $N$-independence of the prefactor. Moreover, they approach a constant value which is at worst a factor $1.5$ above the Rényi-$0.1$ of the target state (represented by the dashed lines), which means no entanglement barrier is present within the accessible range. We can turn this into an estimate on the required bond dimension in the following way. Suppose the optimizer is looking for a circuit that reaches a given error per site $\epsilon/N$. Then the cost function can be resolved at that accuracy, which means the high-accuracy target MPS can be replaced by another one of lower bond dimension, as long as it approximates the original ground state with error much smaller than $\epsilon$. At the same time, we can imagine that the intermediate states also have to be represented to the same $\epsilon/N$ accuracy. Then the intermediate and target bond dimensions we need are bounded by the Rényi-$\alpha$ and $\epsilon/N$ values via Eq.~\eqref{eq:chi_bound}. In panels (i-l) we plot the values of $\chi_{\rm bound}$ obtained from the bulk $\alpha=0.1$ entropies. The dashed line represents the $\chi_{\rm bound}$ obtained from the Rényi-$\alpha$ of the target state, while the dotted line represent its value at $\epsilon/N=10^{-12}$, that is, the precision with which we obtained the MPS representation of the ground state with DMRG. Note that the latter is $4$-$8$ times larger than the actual bond dimension we obtained, giving an idea on the looseness of the bound. Overall, these results indicate that intermediate states are never harder to represent than the target state itself, beyond an $O(1)$ factor, meaning that optimizing these circuits with MPS remains efficient over the range of $N$ and $\epsilon/N$ we can reach.

\subsection{State preparation at different couplings}
\begin{figure}
    \centering
    \includegraphics[width=\linewidth]{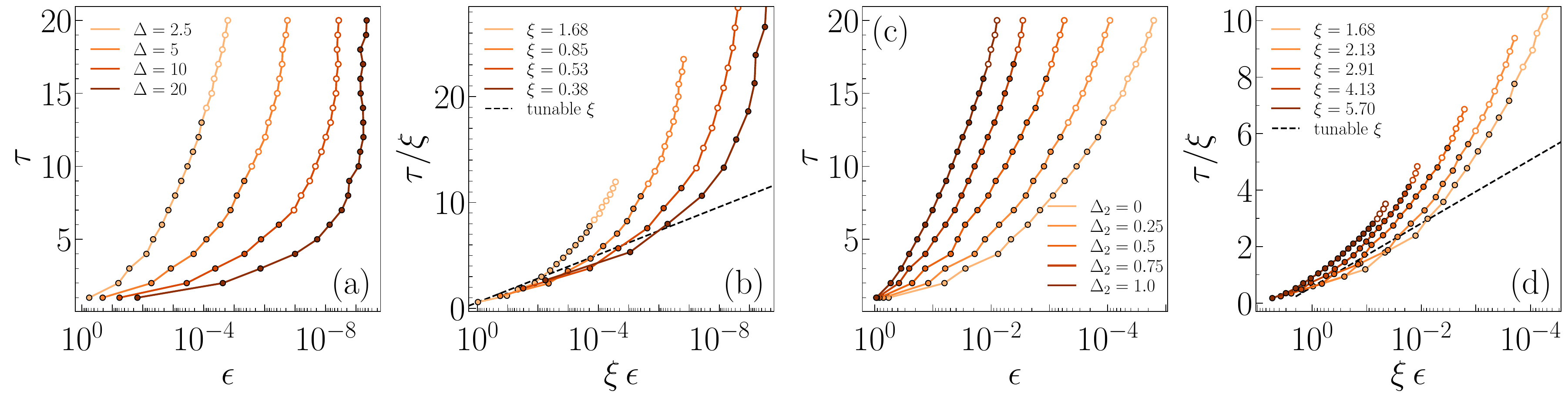}
    \caption{Depth $\tau$ of the brickwork circuit required to prepare ground states of the XXZ family on $N=100$ sites, to global error $\epsilon$, for different values of the couplings $\Delta$ and $\Delta_2$. (a) XXZ ground states with $\Delta_2=0$. (b) Same states, depth and error rescaled by correlation length $\xi$. (c) NNN XXZ ground states with $\Delta=2.5$. (d) Same states, depth and error rescaled by $\xi$. The dashed lines represent the collapse of the family of tunable $\xi$ shown in the inset of Fig.~\ref{fig:xi_scaling}. Full markers indicate points where the gradient norm is below $10^{-8}$.}
    \label{fig:coupling_scaling}
\end{figure}

Finally, we provide additional studies of the preparation of the XXZ family of ground states. Fig.~\ref{fig:coupling_scaling} shows the depth $\tau$ required to reach error $\epsilon$ on $N=100$ sites for the ground states of the XXZ Hamiltonian with different choices of the coupling parameters $\Delta$ and $\Delta_2$. All the states are obtained with ITensors' DMRG with cutoff set to $10^{-12}$, resulting in MPS of bond dimensions ranging from $\chi_{\rm{targ}}=6$ for $(\Delta,\Delta_2)=(20, 0)$ to $\chi_{\rm{targ}}=66$ for $(\Delta,\Delta_2)=(2.5, 1)$. In panel (b) and (d) $\tau$ and $\epsilon$ are rescaled by the correlation length $\xi$. The dashed line correspond again to a fit of the collapse $\tau/\xi$ curves of the family of tunable $\xi$ shown in the inset of Fig.~\ref{fig:xi_scaling}(a). Note that this is the least controlled situation, since varying the coupling parameters changes the entire Schmidt spectrum at each bipartition, meaning we do not expect a simple scaling with the correlation length. These results are obtained by running the optimization in parallel over multiple depths. Filled markers represent points in which the norm of the gradient reached a value of $10^{-8}$, corresponding to a threshold below which the optimizer cannot progress sensibly any further due to numerical noise, meaning these points are effectively local minima.

\section{Automatic differentiation}
Consider a function (computer program) $F:\mathbb{R}^n \to \mathbb{R}^m$ and let $J$ denote its Jacobian. At every point $x \in \mathbb{R}^n$, $J(x)$ is an $m\times n$ matrix. Real and imaginary parts of complex parameters are treated as independent real parameters.

\emph{Automatic differentiation} (AD) calculates the Jacobian by repeatedly using the chain rule. The computational cost heavily depends on the order in which this is done, as we explain now.

First, $F$ is represented as a computational graph, i.e.~a directed acyclic graph, where each arrow is a \emph{primitive} function $F_i$ whose Jacobian is known analytically or, more generally, can be computed efficiently to machine precision. Basic primitives are mathematical operations like addition and multiplication, or elementary functions. Less trivial examples involve matrix factorizations such as the (truncated) singular value decomposition.

For the cost function used in the main text, the computational graph is sketched in Fig.~\ref{fig:computational_graph} and discussed in detail in the next section.

To explain AD, let us consider a computational graph $F = F_L \circ F_{L-1} \circ \dots \circ F_1$ for simplicity, and denote the intermediate values by
\begin{equation}
y_1 = x, \qquad y_{i} = (F_{i-1} \circ \dots \circ F_1)(x),
\end{equation}
such that $y_i$ is the input of $F_i$. Then, at every point the Jacobian is a product of matrices,
\begin{equation}
J(x) = J_L(y_L)\, J_{L-1}(y_{L-1}) \cdots J_1(y_1),
\end{equation}
where $J_i$ is the Jacobian of $F_i$. In the following, we suppress the dependence on the points $y_i$ where it is clear from context. 

Naively, to obtain the Jacobian we would have to calculate all the matrix-matrix products, but this can be avoided. There are two ways to build the Jacobian without calculating matrix-matrix products: the forward mode and the reverse mode, which traverse the computational graph starting from the input or from the output, respectively, and repeatedly only make use of Jacobian-vector or vector-Jacobian products.

\begin{itemize}
    \item The forward mode computes Jacobian-vector products $Jv$, or more precisely $(x,v) \mapsto (F(x), J(x)v)$. Starting from $(y_1, v_1) = (x, v)$, we calculate in each step
    \begin{equation}
    (y_i, v_i) \mapsto (y_{i+1}, v_{i+1}) = \bigl(F_i(y_i),\, J_i(y_i)\, v_i\bigr).
    \end{equation}
    At the end, we obtain $(F(x), J(x)v)$. Effectively, we have calculated the Jacobian-vector product using the chain rule,
    \begin{equation}
    Jv = J_L J_{L-1} \cdots J_1 v,
    \end{equation}
    and evaluated the products from right to left as
    \begin{equation}
    Jv = J_L\bigl(\cdots J_2(J_1 v)\bigr).
    \end{equation}

    \item The reverse mode computes vector-Jacobian products $v^T J$, also known as pullback, $F^*(x)(v) := v^T J(x)$. Note that this definition assumes a standard euclidean inner product to define the transpose, but it can be easily extended to more general cases. In the AD literature, the vectors $v$ are commonly called the adjoints. Repeatedly applying the pullbacks gives
    \begin{equation}\label{eq:vec_Jac}
        v^T J = \bigl(\cdots\bigl((v^T J_L)\, J_{L-1}\bigr)\cdots\bigr) J_1 = \bigl( F_1^*(y_1) \circ \dots \circ F_L^*(y_L) \bigr)(v).
    \end{equation}
    Thus, to apply the reverse mode we proceed as follows. First, we calculate all values $y_i$ and store the results. Then, we evaluate \eqref{eq:vec_Jac} from the output $(y_L)$ back to the input $(y_1=x)$, i.e.~we first calculate $F_L^*(y_L)(v) = v^T J_L(y_L)$, then apply $F_{L-1}^*(y_{L-1})$ to the result, and so on, ending with $F_1^*(y_1)$. Note unlike in the forward-mode, it is necessary to first obtain the intermediate values $y_i$. 

    For a general computational graph, where the output of a node feeds into several other nodes, the corresponding adjoints are summed, see e.g.~\cite{liao2019differentiable}.
\end{itemize}

By calculating the Jacobian-vector or vector-Jacobian products for all basis vectors $v = e_i$, we obtain the full Jacobian. Note that this requires either
\begin{itemize}
    \item $n$ forward-mode passes, giving a cost $\mathcal{O}(n)\times \mathcal{O}(F)$, or
    \item $m$ reverse-mode passes, resulting in a cost $\mathcal{O}(m) \times \mathcal{O}(F)$,
\end{itemize}
where $\mathcal{O}(F)$ is the cost of evaluating the function $F$.

Thus, for a scalar function $F:\mathbb{R}^n \to \mathbb{R}$, reverse-mode AD calculates the gradient $\nabla F$ with only a single reverse-mode pass, at a cost comparable to evaluating $F$ and independent of $n$. However, all intermediate values $y_i$ have to be calculated beforehand and stored, which can require a large amount of memory.

Note that when we calculate vector-Jacobian products, the vector $v^T$ is formally an element of the cotangent space of $\mathbb{R}^{m}$ at $F(x)$. Thus, for $m=1$ the cotangent space is one-dimensional, and it is spanned by a single vector in $\mathbb{R}$. This can  can be chosen as the number $1$. Overall, for a scalar function, $F^*(x)(1) = (\nabla F)^T$, the transpose of the gradient. For example, for the function $F(x) = \sin(x)$, the pullback is the function $F^*(x)(\lambda) =\lambda\cos(x) $, so the ``gradient" is indeed $F^*(x)(1)$.

\subsection{Computational graph for the cost function}
\begin{figure}
    \centering
    \includegraphics[width=\linewidth]{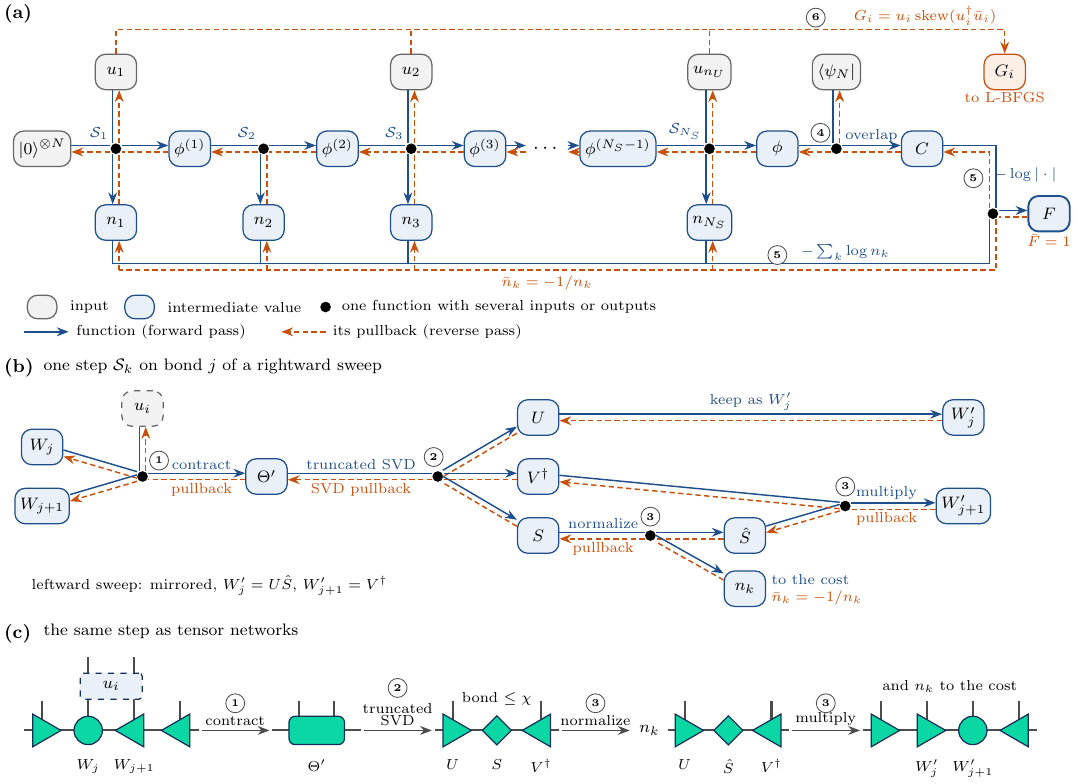}
    \caption{Computational graph of the cost function. Nodes are the values and arrows are the functions: solid blue arrows are the forward pass, and dashed orange arrows are the pullbacks of the backward pass. Arrows that meet at a black dot belong to one function with several inputs or outputs. The numbers mark (1) the contraction with the gate, (2) the truncated SVD, (3) the normalization and the new site tensors, (4) the overlap, (5) the cost, and (6) the Riemannian gradient. (a) The whole graph. The steps $\mathcal{S}_k$ count all SVDs, including those on gate-free bonds, so that $k$ differs from the gate index $i$. The adjoints that reach the fixed inputs $\ket{0}^{\otimes N}$ and $\bra{\psi_N}$ are not used. (b) A single step $\mathcal{S}_k$, acting on the two site tensors of its bond. (c) The same step as tensor networks, for a rightward sweep, with physical legs pointing up: triangles are left and right isometries, circles are the orthogonality center, and diamonds are the singular values. The dashed gate is present only on gate bonds.}
    \label{fig:computational_graph}
\end{figure}

We consider an MPS $\ket{\psi_{\rm{targ}}}$ with open boundary conditions and aim to compute the cost function of Eq.~\eqref{eq:cost},
\begin{equation}
    F(\{u_i\}) = -\log|\braket{\psi_N|\psi_\chi^{(\tau)}}|,
\end{equation}
where $\ket{\psi_\chi^{(\tau)}}$ is the MPS obtained by applying the circuit to the initial product state $\ket{0}^{\otimes N}$, whereby immediately after applying a single gate $u_i$ we truncate the MPS to an MPS with bond dimension upper bounded by $\chi$.

We make the convention to sweep to the right in odd layers and to the left in even layers, which also gives the linear enumeration of all gates $u_1,\dots,u_{n_U}$. We can write
\begin{equation}
    \ket{\psi_\chi^{(\tau)}} = T_\chi u_{n_U}\cdots T_\chi u_1\ket{0}^{\otimes N},
\end{equation}
where $T_\chi$ denotes the truncation, which does not renormalize the state. Note they are non-linear functions.  Numerically, we instead work with the normalized intermediate states
\begin{equation}\label{eq:cg_recursion}
    \ket{\phi^{(i)}} = \frac{1}{n_i}\,T_\chi u_i\ket{\phi^{(i-1)}},\qquad
    n_i=\bigl\|T_\chi u_i\ket{\phi^{(i-1)}}\bigr\|,\qquad
    \ket{\phi^{(0)}} = \ket{0}^{\otimes N}.
\end{equation}
The state $\ket{\phi^{(i)}}$ is stored as an MPS in mixed canonical form, such that when applying the next gate $u_{i+1}$ the orthogonality center of the MPS is on the left/right leg of the gate in odd/even layers, as can be seen in Fig.~\ref{fig:computational_graph}(c). Recall that the norm of the MPS is the norm of the tensor at the orthogonality center.

\paragraph{Forward pass}---
To compute $F$ (the ``forward pass''), we proceed iteratively as follows (essentially as in TEBD \cite{vidal2004efficient}):
\begin{itemize}
    \item Apply $u_i$ to $\ket{\phi^{(i-1)}}$ and then truncate with an SVD, which also moves the orthogonality center one step to the right/left in odd/even layers. This is sketched in Fig.~\ref{fig:computational_graph}(c).
    \item Calculate and store the norm $n_i$ of the MPS from the orthogonality center, and normalize the MPS as in Eq.~\eqref{eq:cg_recursion}. That is, we divide the matrix corresponding to the orthogonality center by $n_i$.
    \item Move the orthogonality center to the leg of the next gate. Here the SVD only discards singular values below the numerical cutoff of $10^{-8}$. We also include the resulting norm, which is equal to $1$ up to this cutoff, in the sum of Eq.~\eqref{eq:cg_cost} below.
\end{itemize}
Note that since before applying a unitary gate the state is always normalized, the norms are related to the discarded singular values $\epsilon_l$ of the corresponding SVD as
\begin{equation}
    n_i^2 = 1 - \sum_l \epsilon_l^2.
\end{equation}
At the end, we have computed $\ket{\phi}\equiv\ket{\phi^{(n_U)}}$, where
\begin{equation}
    \ket{\psi_\chi^{(\tau)}} = \Bigl(\prod_i n_i\Bigr)\ket{\phi}.
\end{equation}
Thus, the function $F$ is equal to
\begin{equation}\label{eq:cg_cost}
    F = -\log|\braket{\psi_N|\psi_\chi^{(\tau)}}| = -\log|\braket{\psi_N|\phi}|-\sum_i \log n_i.
\end{equation}
The final overlap $\braket{\psi_N|\phi}$ is computed with a standard MPS contraction. The full computational graph is sketched in Fig.~\ref{fig:computational_graph}.

\paragraph{Backward pass}---
To compute the gradient, we need to compute the backward pass, as explained in the previous section for a linear computational graph. Our graph also branches, for instance because the singular values determine both $n_i$ and the normalized tensors, and the adjoints are summed at these points. This requires implementing the pullbacks for all arrows. For the truncated SVD, we have adapted the pullback of the julia package MatrixAlgebraKit~\cite{Haegeman_MatrixAlgebraKit_jl_2026}: we keep the full compact SVD, so that the discarded singular values enter directly, in place of the Sylvester equation solved by the package. The other pullbacks are mostly written manually as ChainRulesCore reverse rules, while for elementary functions like the logarithm and the absolute value we made use of the AD package Zygote, which we also use as the overall framework.

\paragraph{Riemannian gradient}---
Finally, the adjoint $\bar u_i$ of each gate is projected onto the tangent space of the unitary group, $G_i = u_i\,\mathrm{skew}(u_i^\dagger\bar u_i)$ with $\mathrm{skew}(A)=(A-A^\dagger)/2$, which gives the Riemannian gradient passed to L-BFGS. Having obtained the Riemannian gradient $G=\{G_i\}$, we test it by comparing the cost function with its linearization along a retraction.

\section{Comparison with sweeping-based optimization}
Let us briefly recall the setup for the sweeping approach, which has been used in several
works~\cite{EvenblyVidal,lin2021realandimaginary,rudolph2024decomposition,szoldra2026scalablepreparation}.
Using the linear enumeration of the gates $\{u_i\}_{i=1,\dots,n_u}$, let us define, similarly to
the above,
\begin{align}
    \ket{\phi^{(i)}_{\rm R}} &= T_\chi u_i \cdots T_\chi u_1 \ket{0}^{\otimes N}, \\
    \ket{\phi^{(i)}_{\rm L}} &= T_\chi u_i^\dagger \cdots T_\chi u_{n_u}^\dagger \ket{\psi_{\rm{targ}}},
\end{align}
with $\ket{\phi^{(0)}_{\rm R}}=\ket{0}^{\otimes N}$ and $\ket{\phi^{(n_u+1)}_{\rm L}}=\ket{\psi_{\rm{targ}}}$.
For $\chi$ large enough that there is no truncation, for any $i$
\begin{equation}
    \braket{\psi_N|\psi_\chi^{(\tau)}} = \braket{\phi^{(i+1)}_{\rm L}|\phi^{(i)}_{\rm R}}
    = \braket{\phi^{(i+1)}_{\rm L}|\,u_i\,|\phi^{(i-1)}_{\rm R}}
    =: \mathrm{Tr}\left(u_i E_i^\dagger\right),
\end{equation}
where we implicitly defined the environment tensor $E_i$, a $4\times4$ matrix obtained by
contracting $\bra{\phi^{(i+1)}_{\rm L}}$ and $\ket{\phi^{(i-1)}_{\rm R}}$ over everything except the
legs of $u_i$. The constrained optimization problem
\begin{equation}
    \max_{u_i,\,u_i^\dagger u_i = \openone} \left|\mathrm{Tr}\left(u_i E_i^\dagger\right)\right|
\end{equation}
is known as the unitary Procrustes problem, and its solution is obtained from the SVD of the
environment,
\begin{equation}\label{eq:sweeping_step}
     \mathop{\mathrm{argmax}}_{u_i}\left|\mathrm{Tr}\left(u_i E_i^\dagger\right)\right| = UV^\dagger,
     \quad \text{for } E_i = USV^\dagger,
\end{equation}
up to an irrelevant global phase. A sweeping algorithm thus works as follows. Given some initial
$\{u_i\}_{i=1,\dots,n_u}$, compute and store all $\ket{\phi^{(i)}_{\rm L}}$, then repeat:
\begin{enumerate}
    \item Bottom-up: for $i=1,\dots,n_u$, replace $u_i$ with the optimal gate~\eqref{eq:sweeping_step}
    and compute $\ket{\phi^{(i)}_{\rm R}} = T_\chi u_i \ket{\phi^{(i-1)}_{\rm R}}$ with the new gate.
    \item Top-down: for $i=n_u,\dots,1$, replace $u_i$ with the optimal gate~\eqref{eq:sweeping_step}
    and compute $\ket{\phi^{(i)}_{\rm L}} = T_\chi u_i^\dagger \ket{\phi^{(i+1)}_{\rm L}}$ with the new gate.
\end{enumerate}
Each pass only reuses states that are consistent with the current gates: the bottom-up pass needs
$\ket{\phi^{(i+1)}_{\rm L}}$, which depends only on gates not yet updated in that pass, and vice versa.

In the presence of truncation, a few remarks are in order. Since the truncation is non-linear,
applying the unitaries to the product state or their adjoints to the target state $\ket{\psi_{\rm{targ}}}$
is not equivalent, and the environment is no longer the exact linearization of the cost function,
which would instead be given by its gradient. Moreover, the environment ignores the contribution
of the discarded norms to the cost. However, since the cost rewards circuits whose truncation
error is small, the algorithm derived without truncation still works for the small truncation
errors we find in practice.

Indeed, in the case we study below, we find that replacing $E_i$ by the exact gradient of the cost function does not change the updates within significant digits.

\paragraph{Comparison to L-BFGS}---
We chose the $N=100$, $\xi=1$ MPS state $\ket{\psi_{\rm{targ}}}$ to compare the performance of the sweeping
algorithm with that of the full gradient-based L-BFGS method. Both methods use the same truncation
($\chi=20$, cutoff $10^{-8}$) and their errors are evaluated with the same cost. Note that one sweep
(bottom-up followed by top-down) updates every gate twice, and its wall time is about twice that
of one L-BFGS step, which updates all gates once (including its line search). Half a sweep and one
L-BFGS step thus take the same wall time within 20 percent, and we measure the effort in passes:
one L-BFGS step counts as one pass, and one sweep as two.

To compare the two optimizers within the sequential protocol of the main text, we run them from
identical starting circuits: for each depth $\tau\in\{3,\dots,8\}$, the converged
depth-$(\tau-1)$ circuit plus one near-identity layer, drawn with three different random seeds.
L-BFGS uses the stopping criterion of the main text and reaches a final error $\epsilon_{\rm L}$.
The sweeps stop as soon as they reach $\epsilon_{\rm L}$, or after $2.5\times10^5$ sweeps. We
compare the final errors and the number of passes each method needs to first reach
$2\epsilon_{\rm L}$.

\begin{figure*}
    \centering
    \includegraphics[width=\textwidth]{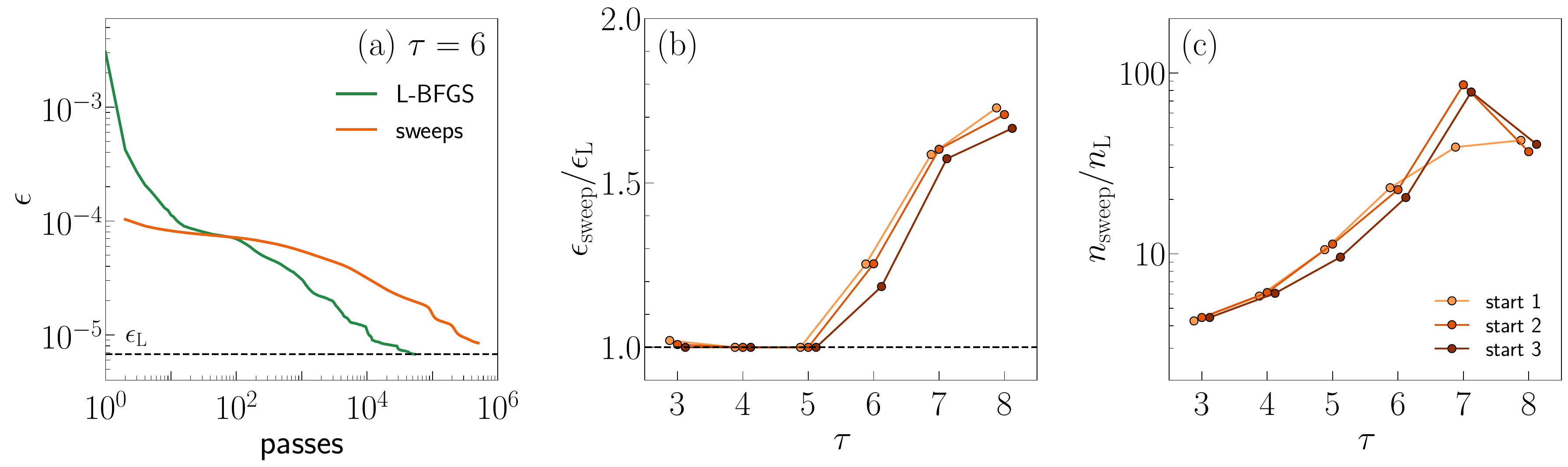}
    \caption{L-BFGS with simultaneous update of all gates against the sweeping approach from identical starting circuits ($N=100$, $\xi=1$,
    $\chi=20$). (a) Error against passes at $\tau=6$ for one starting circuit; the dashed line is
    the final L-BFGS error $\epsilon_{\rm L}$. (b) Final error of the sweeps relative to
    $\epsilon_{\rm L}$ and (c) ratio of the passes needed to first reach $2\epsilon_{\rm L}$,
    for three starting circuits per depth (points slightly offset horizontally).}
    \label{fig:sweeps}
\end{figure*}

The results are shown in Fig.~\ref{fig:sweeps}. In the first few passes the sweeps are faster:
at $\tau=6$, the error after a single sweep is about 4 times lower than after the first two
L-BFGS steps [Fig.~\ref{fig:sweeps}(a)]. L-BFGS catches up after about 50 to 100 passes and is
ahead from then on. For $\tau\le5$ both methods converge to the same minimum (within 2 percent),
but the sweeps need 4 to 11 times more passes to reach $2\epsilon_{\rm L}$, and this factor grows
with depth. For $\tau=6,7,8$ the sweeps do not reach $\epsilon_{\rm L}$ within the budget and
stall 1.2 to 1.7 times above it, with the gap growing with depth [Fig.~\ref{fig:sweeps}(b)], and
they need 20 to 86 times more passes than L-BFGS to come within a factor two of it
[Fig.~\ref{fig:sweeps}(c)].

\end{document}